\pdfoutput=1
\documentclass[twoside]{article}

\usepackage[preprint]{aistats2027}

\usepackage[numbers,sort&compress]{natbib}

\usepackage{amsmath,amssymb,amsthm}
\usepackage{graphicx}
\usepackage{booktabs}
\usepackage{array}
\usepackage{float}
\usepackage{algorithm}
\usepackage{algorithmic}
\usepackage{xcolor}
\definecolor{linkblue}{RGB}{0,62,140}
\usepackage[colorlinks=true,linkcolor=linkblue,citecolor=linkblue,urlcolor=linkblue,pdftitle={Certifying and Correcting Silent MCMC Failures: From Variable Selection to Protein Alignment},pdfauthor={Kourosh Mirsohi, Melika Gorgi, Ali Zakeri}]{hyperref}
\usepackage{microtype}
\newtheorem{theorem}{Theorem}
\newtheorem{proposition}{Proposition}
\newtheorem{lemma}{Lemma}
\newtheorem{corollary}{Corollary}
\theoremstyle{definition}

\newcommand{\E}{\mathbb{E}}
\newcommand{\Sn}{\mathfrak{S}_n}
\newcommand{\TV}{\mathrm{TV}}
\newcommand{\Unif}{\mathrm{Unif}}
\newcommand{\wC}{\omega_{\mathrm C}}

\begin{document}
\runningtitle{Certifying and Correcting Silent MCMC Failures}
\runningauthor{Mirsohi, Gorgi, Zakeri}

\twocolumn[
\aistatstitle{Certifying and Correcting Silent MCMC Failures:\\ From Variable Selection to Protein Alignment}
\aistatsauthor{Kourosh Mirsohi$^{1,*}$ \And Melika Gorgi$^{2}$ \And Ali Zakeri$^{1}$}
\vspace{8pt}
\aistatsaddress{$^{1}$Department of Computer Science, University of California, Irvine\\[2pt] $^{2}$Center for Complex Biological Systems, University of California, Irvine}
]

\begingroup
\renewcommand{\thefootnote}{}
\begin{NoHyper}\footnotetext{$^{*}$Corresponding author: \texttt{mirsohi@gmail.com}. Other authors: \texttt{mgorgi@uci.edu}, \texttt{azakerij@uci.edu}.}\end{NoHyper}
\endgroup

\begin{abstract}
Several Markov chain Monte Carlo (MCMC) runs can agree because they have all missed the same region of a discrete posterior. If that region carries substantial mass, thermodynamic integration (TI) can underestimate the marginal likelihood even when convergence diagnostics raise no alarm. A single feasible configuration can expose the error because its contribution to the marginal likelihood already gives a lower bound on the whole sum. We call this configuration a \emph{witness}. The same argument gives a test for an individual chain that permits arbitrary dependence among its draws. To estimate the missing mass, we use the witness to divide the state space into two regions, run TI within each, and combine their contributions. The lower bound certifies underestimation on 23 of 24 strong-signal variable-selection problems and, for both random seeds, on 12 of 22 protein contact-network pairs. The regional estimates depend on mixing within each region. Passing the proposed screen does not guarantee their accuracy: on held-out synthetic problems it reduced the share of wrong returned estimates from 60\% to 33\%, short of our pre-registered target of 10\%.
\end{abstract}

\section{INTRODUCTION}\label{sec:intro}

Consider 40 independent fair bits and a likelihood that rewards agreement with the all-ones string. With $k$ ones, the log-likelihood is $56\,2^{k-40}$. The all-ones string alone contributes $2^{-40}e^{56}$ to the evidence, so the log evidence must be at least $56-40\log 2\approx28.27$ nats. Yet in five runs of thermodynamic integration (TI) using single-bit flips, every estimate was below 0.001. No retained draw had more than 36 ones. Estimating the contributions of the two regions ($k\le36$ and $k\ge37$) separately, with twice the total proposals, gave log evidence between 28.12 and 28.30. Summing exactly over the 41 possible counts gives 28.2741 (Appendix~\ref{app:toy}, Figure~\ref{fig:toy}).

We study this failure in Bayesian variable selection \citep{george1993variable} and protein contact-network alignment. Two conformations of the same protein have known residue correspondences, but their contacts can change as the structure moves \citep{vendruscolo1997recovery,greene2003uncovering,brinda2005network,dipaola2013protein}. A posterior over matchings asks how much correspondence one can recover from contact topology alone \citep{goldman1999algorithmic,caprara2004optimal}. We use the known correspondence only for evaluation. Appendix~\ref{app:valid} discusses the structural interpretation.

In both settings, many individually poor configurations can dominate near the prior. As the likelihood gains influence, the posterior mass may shift sharply to a smaller, high-scoring region. We call these regions \emph{diffuse} and \emph{condensed}, respectively. Near such a transition \citep{zdeborova2016statistical,riccitersenghi2019typology}, low-probability configurations can separate the two regions and slow local Metropolis--Hastings (MH) chains \citep{metropolis1953equation,hastings1970monte}.

TI integrates the mean log-likelihood along a path from the prior to the posterior \citep{friel2008marginal,calderhead2009estimating,friel2014improving}. If all chains remain diffuse after the mass shifts, those means can stay too low while between-chain diagnostics show little disagreement \citep{gelman1992inference,brooks1998general,vehtari2021rank,lambert2022rstar}. Such shared trapping has been observed in graph alignment \citep{gorgi2026auditing}, where score traces can look converged while node marginals are wrong \citep{gorgi2026goodscores}.

A configuration found by search, the \emph{witness}, gives us a check on the TI estimate. Section~\ref{sec:cert} extends the elementary permutation bound of \citet{gorgi2026auditing} to power posteriors and explains when a witness can expose missing mass. Quantifying that mass takes more work. In Section~\ref{sec:two} we use similarity to the witness to partition the state space, estimate the normaliser of each region, and combine them. A final screen checks for evidence that a restricted chain also missed a basin. Table~\ref{tab:map} distinguishes the conclusions these steps support. Our contributions are the power-posterior form of the witness bound and its relation to TI error (Section~\ref{sec:cert}), a witness-anchored regional estimator with a screen (Section~\ref{sec:two}), and an evaluation on variable selection and protein alignment with exact or Monte Carlo references (Section~\ref{sec:exp}).

\begin{table}[t]
\caption{What can be inferred from the witness and the sampling runs. The statistical test uses a known upper bound on low-likelihood mass.}\label{tab:map}
\centering\small\setlength{\tabcolsep}{3pt}
\begin{tabular}{>{\raggedright\arraybackslash}p{0.14\columnwidth}>{\raggedright\arraybackslash}p{0.34\columnwidth}>{\raggedright\arraybackslash}p{0.44\columnwidth}}
\toprule
step & information used & conclusion\\
\midrule
Certify (TI) & witness and reported log evidence & a positive deficit proves underestimation\\
Certify (chain) & witness and largest sampled log-likelihood & a level-$\alpha$ test with dependent draws\\
Correct & regional anchors and restricted chains & estimates of region weights and evidence\\
Screen & checks with independent seeds & empirical grounds to return or withhold an estimate\\
\bottomrule
\end{tabular}
\end{table}

\section{SETTING AND NOTATION}\label{sec:setup}

Let $\mathcal X$ be a finite set, such as the candidate models in variable selection. Write $\rho(x)\ge0$ for the prior weight of configuration $x$, with $\rho(\mathcal X)=\sum_x\rho(x)>0$, and $L(x)>0$ for its likelihood. The posterior probability of $x$ is $\mu(x)=\rho(x)L(x)/Z$, where $Z=\sum_x\rho(x)L(x)$. For a normalised prior, $Z$ is the marginal likelihood. We allow unnormalised base weights and give the conversion for graph alignment below. Write $\ell=\log L$. Raising $L$ to a power $\lambda\in[0,1]$ gives a path of distributions $\mu_\lambda\propto\rho L^\lambda$ from the prior to the posterior. Their log normalisers satisfy
\[
\Lambda(\lambda)=\log\textstyle\sum_x\rho(x)L(x)^\lambda,\qquad\Lambda'(\lambda)=\E_{\mu_\lambda}\ell,
\]
with $\Lambda(1)=\log Z$. TI starts at the known value $\Lambda(0)=\log\rho(\mathcal X)$, called the \emph{anchor}, and integrates estimates of $\E_{\mu_\lambda}\ell$ along a grid \citep{friel2008marginal,gelman1998simulating}. Standard TI uses unrestricted chains at the grid points. We abbreviate it as FP-TI in the tables after Friel and Pettitt. All logs are natural, so differences in log evidence are measured in nats.

\textbf{Variable selection.} A binary vector $\gamma\in\{0,1\}^p$ records which of the $p$ predictors enter a regression. Each predictor has prior inclusion probability $h$ independently, subject to a size cap where specified. Integrating out the regression parameters under Zellner's $g$-prior gives the model likelihood $L(\gamma)$ \citep{liang2008mixtures}. A local step adds, drops or swaps a predictor \citep{yang2016computational}. Other approaches include stochastic search and informed proposals \citep{hans2007shotgun,bottolo2010evolutionary,zanella2020informed}.

\textbf{Graph alignment.} Let $A$ and $B$ be adjacency matrices of two graphs on $n$ vertices. A permutation $\pi\in\Sn$ matches vertex $i$ of $A$ to vertex $\pi(i)$ of $B$. The score $S(\pi)=\sum_{i<j}A_{ij}B_{\pi(i)\pi(j)}$ counts edges preserved by the matching. With counting measure as $\rho$ and inverse temperature $\beta$, the distribution is $\mu_\beta(\pi)\propto e^{\beta S(\pi)}$ \citep{mezard2009information,pedarsani2011privacy,cullina2016improved,ding2021efficient}. Tempering the likelihood simply rescales $\beta$, so we index this path directly by $\beta$ and integrate the mean score $S$.

When $B$ is a relabelled copy of $A$ with independent edge flips of probabilities $p_{ab}=P(B=b\mid A=a)$, this distribution is the posterior under a uniform prior at $\beta=\log\{p_{11}p_{00}/(p_{10}p_{01})\}$. Appendix~\ref{app:proofs} gives the data constant converting $\Lambda(\beta)-\log n!$ to log evidence. For proteins, $\beta$ indexes inference over matchings.

\begin{figure*}[t]
\centering
\includegraphics[width=0.76\textwidth]{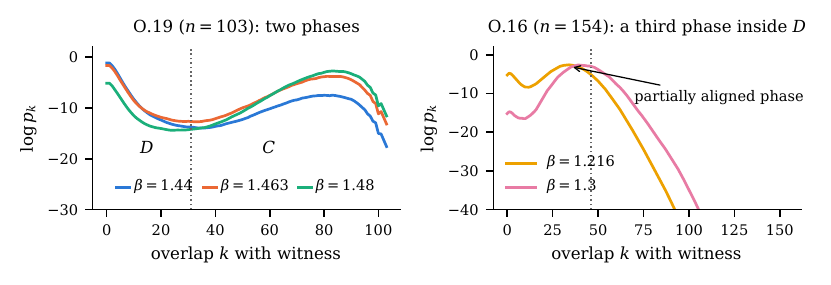}
\vspace{-3mm}
\caption{Overlap profiles for two protein pairs. Each panel plots $\log p_k$ estimated from narrow overlap windows around a witness found from the graphs alone. On O.19 (left), the dotted split separates two peaks that exchange weight near $\beta_c=1.463$. On O.16 (right), the peak near $k=34$ lies on the diffuse side of the split and dominates around $\beta=1.2$--$1.3$. A chain confined to the diffuse region can still miss this peak.}
\label{fig:profiles}
\end{figure*}

\textbf{Overlap.} We measure similarity to a witness $w$ by the number $k$ of positions agreeing with $w$ in a permutation, or by the number $|\gamma\cap w|$ of shared predictors in a regression model. Plotting $p_k=\mu(k(x)=k)$ reveals where posterior mass accumulates. A peak in this profile corresponds to a basin in the potential $-\log p_k$ \citep{franz1995recipes}. On protein pair O.19, two peaks near $0$ and $0.8n$ exchange weight across the transition $\beta_c$, where their regions have equal mass (Figure~\ref{fig:profiles}). The intervening dip is about 10 nats deep. A random transposition swaps the images of two vertices, so the chain must pass through low-mass overlap levels to cross the dip (Appendix~\ref{app:proofs}, Proposition~\ref{prop:bottleneck}). Such barriers do not require disconnected or symmetric graphs: \citet{gorgi2026goodscores} construct connected graphs without nontrivial automorphisms in which every transposition path from the best alignment to one scoring a single unit lower passes through a large score deficit. O.16 also has a third basin at intermediate overlap.

\section{CERTIFY: WHAT ONE WITNESS GUARANTEES}\label{sec:cert}

A witness is a configuration $w$ with positive base mass. Its contribution bounds $Z$ from below. The same denominator bound limits how much posterior probability can lie below a given likelihood.

\begin{theorem}[Power-posterior witness bound]\label{thm:witness}
For every $w$ with $\rho(w)>0$, every $s\in\mathbb R$ and every $\lambda\in[0,1]$,
\[
\mu(\ell\le s)\le\exp\{\Lambda_s(\lambda)+(1-\lambda)s-\ell(w)-\log\rho(w)\},
\]
where $\Lambda_s(\lambda)=\log\sum_{\ell\le s}\rho L^\lambda\le\Lambda(\lambda)$. The term $\ell(w)+\log\rho(w)$ may be replaced by any lower bound on $\log Z$. Examples are $F_W(1)=\log\sum_{x\in W}\rho L$ for a set $W$, and $\E_q(\ell+\log\rho)+H(q)$ for a distribution $q$ supported on $\{\rho>0\}$ with entropy $H(q)$.
\end{theorem}

On the set $\{\ell\le s\}$ we have $L\le L^\lambda e^{(1-\lambda)s}$. Summing bounds the numerator of its posterior probability, while $\rho(w)L(w)$ bounds the denominator from below. A set of witnesses or a distribution $q$ can provide a stronger denominator. The distributional form is the usual evidence lower bound (ELBO) from the Gibbs variational principle \citep{wainwright2008graphical}. It gives a computable floor when its expectation and entropy can be evaluated exactly. For permutations at $\beta\ge0$, using $\lambda=0$ and the full base mass recovers the bound $\mu(S\le s)\le n!\,e^{\beta(s-S(w))}$ of \citet{gorgi2026auditing}.

\textbf{Checking an evidence estimate.} At any point on the path, the witness gives $\Lambda(\lambda)\ge\lambda\ell(w)+\log\rho(w)$ (Appendix~\ref{app:proofs}, Corollary~\ref{cor:floor}). We call the right-hand side the \emph{witness floor}. If a reported estimate falls below it by $d$ nats, its underestimate is at least $d$ nats. This conclusion is deterministic and holds however the estimate was obtained. It also holds for any configuration with $\rho(w)>0$, so the witness need not be optimal: a poor witness can miss an error, but it cannot report one that is not there. An estimate above the floor can still be inaccurate.

\textbf{Testing a chain.} Let $M$ be the largest log-likelihood among the retained draws. If even this draw has low likelihood, all the draws lie in a set whose posterior probability the witness can bound. Using the full normaliser in Theorem~\ref{thm:witness} gives $U(s)=\exp\{\Lambda(\lambda)+(1-\lambda)s-\ell(w)-\log\rho(w)\}$. If at least one draw has law $\mu$, then $P(U(M)\le\alpha)\le\alpha$, even for dependent draws and a data-dependent choice of $w$ and $\lambda$ (Appendix~\ref{app:proofs}, Corollary~\ref{cor:test}). At $\lambda=0$ the normaliser is known, so rejection gives a level-$\alpha$ test, the \emph{per-chain certificate}. At positive $\lambda$, substituting a TI estimate for $\Lambda(\lambda)$ gives an approximate diagnostic, which we call \emph{TI-based}.

\textbf{When can the floor detect a trapped run?} Consider an idealised TI run that explores one region $D$ perfectly at every grid point and never visits its complement $C$, which contains $w$. Write $F_R(\lambda)=\log\sum_{x\in R}\rho(x)L(x)^\lambda$ for the log normaliser of region $R$. The quantity $s_C=-\log\mu_\lambda(w\mid C)=F_C-\lambda\ell(w)-\log\rho(w)$ measures how much of the weight in $C$ the single witness misses. It is small when the witness accounts for most of that region.

\begin{proposition}[Anatomy of stuck TI]\label{prop:anatomy}
Assume $\rho(D)>0$. Suppose TI integrates $\E_{\mu_u(\cdot|D)}\ell$ over $u\in[0,\lambda]$ exactly from the anchor $\Lambda(0)$. Its output is then $\hat\Lambda(\lambda)=F_D(\lambda)+c_D$ with $c_D=-\log\mu_0(D)\ge0$. Let ${\rm Err}=\Lambda-\hat\Lambda$ be the true error and ${\rm Err}_{\rm cert}=\lambda\ell(w)+\log\rho(w)-\hat\Lambda$ the error certified by the floor. Then
\begin{align*}
\text{(a)}\ &{\rm Err}=\log(1+e^{F_C-F_D})-c_D,\\
\text{(b)}\ &{\rm Err}-{\rm Err}_{\rm cert}=-\log\mu_\lambda(w)=s_C-\log\mu_\lambda(C),\\
\text{(c)}\ &{\rm Err}_{\rm cert}>0\iff F_D+c_D<\lambda\ell(w)+\log\rho(w),\\
\text{(d)}\ &{\rm Err}_{\rm cert}\le-s_C-c_D\le0\quad\text{if }F_C\le F_D.
\end{align*}
Let $F_C(\lambda_c)=F_D(\lambda_c)$ and $\lambda>\lambda_c$. Detection then requires $\lambda-\lambda_c>\delta=\{s_C(\lambda_c)+c_D\}/\{\ell(w)-\E_{\mu_{\lambda_c}(\cdot|D)}\ell\}$, with a positive denominator. With a set $W$ or a distribution $q$ in place of $w$, the gap in (b) becomes $-\log\mu_\lambda(W)$ or ${\rm KL}(q\,\|\,\mu_\lambda)$.
\end{proposition}

The offset $c_D$ arises because the run starts at the prior mass of the whole space but integrates means from $D$ alone. By part (b), the difference between the actual error and the signed deficit equals $-\log\mu_\lambda(w)$. A witness with substantial posterior probability therefore captures much of the error. In the enumerable strong-signal examples, the floor captures the true error to within 0.38 nats. In graph alignment, many near-optimal permutations can share the condensed region's mass, leaving each with a small individual probability.

Part (d) explains why a violation can appear well after the transition. At equal region weights the signed deficit is still $-s_C-c_D$. The score advantage of the witness over a typical state in $D$ determines how quickly that gap can close. The delay $\delta$ is a necessary waiting distance along the idealised path, derived from the convexity of $F_D$ (Appendix~\ref{app:proofs}). The per-chain test can have little power on permutations because at $\lambda=0$ it must allow for $n!$ possible configurations. Its performance can therefore differ sharply from that of the evidence floor on the same problem.

\begin{figure*}[t]
\centering
\includegraphics[width=0.88\textwidth]{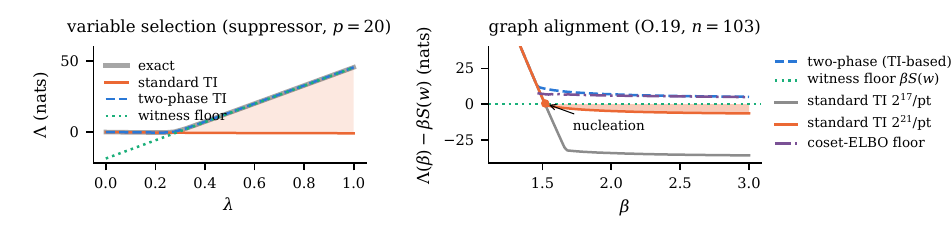}
\vspace{-3mm}
\caption{A witness can certify an underestimate even without a reference. On the left, an enumerable suppressor design ($p=20$) shows standard TI following the null branch and ending 46 nats below the exact log evidence. The witness accounts for all but 0.14 nats of that error. On the right, for O.19, the vertical axis is relative to the witness floor $\beta S(w)$. Both standard-TI runs (seed 101, $2^{17}$ or $2^{21}$ proposals per point) remain below the floor even after mean overlap exceeds $0.3n$. The two-phase curve is an estimate.}
\label{fig:take}
\end{figure*}

\section{CORRECT AND SCREEN: WITNESS-ANCHORED TWO-PHASE TI}\label{sec:two}

A floor violation proves that TI underestimated the normaliser. To estimate how much mass the run missed, we calculate the contribution of each region on a common scale.

Choose an integer overlap threshold $k_0$. For permutations with $n\ge4$ we use $2\le k_0\le n-2$. Call $C=\{k\ge k_0\}$ the condensed region and $D=\{k<k_0\}$ the diffuse region. Either region may contain several basins. Their unnormalised masses are $e^{F_C}$ and $e^{F_D}$. Adding them gives the total mass, and dividing the first by the total gives the condensed-region probability $\wC$. With $\sigma$ denoting the logistic function,
\begin{align}
\Lambda&=\log(e^{F_C}+e^{F_D}),\qquad\wC=\sigma(F_C-F_D),\nonumber\\
\mathcal P_\lambda&=\mu_\lambda(C)\,\mathcal P_{\lambda|C}+\mu_\lambda(D)\,\mathcal P_{\lambda|D}\label{eq:mix}
\end{align}
where $\mathcal P_{\lambda|R}$ denotes a marginal conditional on region $R$. The same identity holds for any finite partition, $Z=\sum_j e^{F_{R_j}}$ at the posterior endpoint. Each additional term needs a reliable anchor and representative within-region draws. To estimate the two terms, we reject proposed moves that leave the current region. The resulting chains target $\mu_\lambda(\cdot\mid R)$, and the mean log-likelihood within each region gives $F_R'(\lambda)$. Integrating that mean recovers changes in $F_R$. An anchor supplies the starting value that puts both integrals on the same scale.

\textbf{Choosing the anchors.} At $\lambda=0$ the regional prior masses are available exactly. In variable selection we use $C=\{\gamma\supseteq w\}$, so every model in $C$ includes the witness predictors. Without a size cap, $\rho(C)=h^{|w|}$. The size cap at $p=200$ introduces binomial-tail factors (Appendix~\ref{app:details}). We integrate both regions upward from their prior anchors. For permutations, the number of states of overlap $j$ is $\binom nj d_{n-j}$, where $d_m$ counts derangements of $m$ objects. Divided by $n!$, these counts give the exact law of the number of fixed points of a uniform random permutation. Exact sums over permutations also give the moments of Haar-random unitaries and quantum states \citep{collins2006integration,mirsohi2026exact}. Summing these counts for $j<k_0$ anchors $D$ at $\beta=0$.

The same count is available for $C$, but in our alignment problems a chain started uniformly there has difficulty finding the high-scoring matchings. We therefore start at the witness at a large inverse temperature $\beta_{\rm hi}$ and integrate the mean score \emph{downward}. To anchor this path, take $W$ to contain $w$ and all permutations one transposition from it, choosing $k_0$ so that $W\subseteq C$. Then
\[
F_C(\beta_{\rm hi})=\log\textstyle\sum_{\pi\in W}e^{\beta_{\rm hi}S(\pi)}-\log\mu_{\beta_{\rm hi}}(W\mid C).
\]
The sum over $W$ has only $1+\binom n2$ terms, each known exactly. The remaining term is the log probability of $W$ within $C$. To estimate it, we require successively higher overlap and multiply the conditional fractions reaching each level. This \emph{nested reference} makes the high-$\beta$ anchor a Monte Carlo estimate. In the enumeration check at $n=10$, its mean log-fraction estimate was within 0.02 nats of the exact value (Appendix~\ref{app:exact}).

\textbf{Reading the estimates.} Substituting the regional TI estimates in \eqref{eq:mix} gives the evidence, region weights and marginals along the path. A crossing of the two estimated log normalisers locates $\hat\beta_c$, where the regions have equal estimated weight (Algorithm~\ref{alg:two}, Appendix~\ref{app:details}). We can also compare the fraction $\hat\nu(C)$ of draws that an existing chain spent in $C$ with $\hat\wC$. Using the true $\wC$ would give a lower bound on the total-variation (TV) distance between the chain's empirical distribution and the posterior. Using $\hat\wC$ gives the TI-based \emph{occupancy error}, $|\hat\nu(C)-\hat\wC|$.

With the stated split, random transpositions connect each permutation region. The estimates are consistent as chain lengths grow and the grid is then refined (Proposition~\ref{prop:cons}, Appendix~\ref{app:proofs}). Convexity of $F_R$ gives a quadrature bracket from exact means; a bracket from sampled means is only a diagnostic (Table~\ref{tab:budget}). A chain that misses a basin can give precise-looking means throughout the grid.

\textbf{Screening for missed structure.} O.16 illustrates this second failure. The diffuse region contains a partially aligned basin that a chain near zero overlap can miss (Figure~\ref{fig:profiles}). After observing O.16, we fixed five checks at $\hat\beta_c$ (Table~\ref{tab:rules}). We measure how often chains visit the boundary, compare two starts within each region, and compare the inferred region weight with an independent overlap profile assembled from short overlapping windows \citep{dinner2020stratification}. We also flag a basin with more than 5\% of the mass when its peak lies in $(0.1n,k_0+0.05n)$. In an initial test on 20 synthetic pairs the rules flagged all constructed partial-phase cases with a crossing and none of the controls (Appendix~\ref{app:valid}).

The released screen uses two seeds because an individual check can change with the seed. The estimate passes if both sets of checks pass. It is labelled \emph{multi-phase} if both detect the intermediate basin. An \emph{unresolved} outcome allows one retry with two fresh seeds on the same estimate. We report the retry separately and withhold the estimate unless an attempt passes. Section~\ref{sec:q4} measures how often this procedure still returns an inaccurate result.

\section{EXPERIMENTS}\label{sec:exp}

We used variable selection to check the floor against exact evidence and graph alignment to study what can be learned when enumeration is infeasible. In both applications, the witness search uses only information available to the estimator. Known models, residue correspondences and independent reference estimates enter the evaluation where specified below.

\textbf{Variable selection.} We studied two ways a chain can miss a high-probability regression model. In the \emph{suppressor} design, six correlated predictors explain the response jointly, yet any partial block scores below the null model. In the \emph{decoy} design, a noisy summary of the block explains enough of the response to trap a local chain. We considered each design at $p=20$, where all $2^{20}$ models can be enumerated, and at $p=200$. We select the highest log-posterior candidate from model searches and states visited by non-oracle chains (Appendix~\ref{app:sensitivity}). The fixed-posterior chains run for $2^{20}$ steps. Standard TI uses $2^{16}$ steps at each of 41 points $\lambda_i=(i/40)^4$ (Appendix~\ref{app:details}).

\textbf{Protein alignment.} Our 22 pairs comprise two AdK comparisons \citep{muller1992structure,muller1996adenylate} and 20 pairs from PSCDB \citep{amemiya2012pscdb}, ranging from 50 to 239 residues. Labels such as O.19 identify a PSCDB category and pair. We connect residues more than two positions apart in sequence whose C$_\alpha$ atoms lie within 8\,\AA. We randomly relabel the second graph and withhold the sequence from the search. Four annealing runs supply the initial witness. If a restricted chain finds a higher score, we update the witness and restart the estimate. The regional TI grid uses the nearest integer to $0.3n$ (ties to even) as the overlap split, $\beta_{\rm hi}=6$ and a spacing of 0.02 in $\beta$. The base budget per grid point is $2^{18}$ steps for reference comparisons and $2^{17}$ for the 22-pair survey, quadrupled on $[1,2.5]$. We call the search, estimation and screening steps together the \emph{pipeline}.

\subsection{Q1: Does the Floor Certify TI Failures?}\label{sec:q1}

\emph{Variable selection.} In all 12 suppressor instances standard TI gave a negative log Bayes factor against the null model although one model alone gave a positive floor (Figure~\ref{fig:take}). Across both strong-signal designs the floor certified underestimation in 23 of 24 instances, by up to 46 nats at $p=20$ and 112 at $p=200$ (Table~\ref{tab:bvs}). At $p=20$ the signed deficit was within 0.06--0.38 nats of the exact error. At $p=200$ only the deficit is certified; the estimate of total error comes from regional TI. The enumerable weak-signal control gave no alarm.

\emph{Proteins.} We ran standard TI on all 22 pairs, starting random-transposition MH at a uniform random permutation and integrating over $\beta\in[0,3]$. At $\beta=3$, both seeds fell below the floor on 12 pairs, and at least one did so on 16. On 10 of the 16 pairs for which the regional procedure withheld an estimate, the floor still certified underestimation on both seeds. The signed deficit at $\beta=3$ had a median of 19 nats across runs and reached 115 nats on N.75. Each run used $2^{29.6}$ proposals, compared with $2^{28.6}$--$2^{29.3}$ for the first two-seed pipeline attempt in the reference comparisons. A retry can raise that cost to $2^{29.9}$. With one sixteenth of the standard-TI budget, both seeds fell below the floor on 19 pairs (Appendix~\ref{app:r15cert}).

Parallel-tempering TI also fell below the floor on 18 of 22 pairs at $\beta=3$ (median signed deficit 86 nats), although its chains reached the witness score on every pair. Finding the condensed region was easier than weighing it. This comparison used one seed, uniform random starts, 64 uniformly spaced rungs and $2^{29}$ proposals. Both TI protocols use the higher of the cached witness score and the best score visited during that run. A structured variational floor increased the median bound by 7.3 nats at $\hat\beta_c+0.1$ and certified both high-budget standard-TI seeds on 16 pairs at $\beta=3$. Appendix~\ref{app:r15cert} gives its construction. It also tests Proposition~\ref{prop:anatomy}(d) as a prediction of whether each run is certified before it nucleates; the prediction was correct for 104 of 110 runs.

\begin{table*}[t]
\caption{Variable selection over six seeds per strong-signal design. A positive certified FP error is the amount by which the witness floor exceeds standard TI (FP). The comparison uses exact log evidence at $p=20$ and an estimated reference from two-phase TI (2P) at $p=200$ ($^\dagger$, replicate half-spread $\le0.06$ nats). The 2P error at $p=20$ is absolute. The last three columns count per-chain rejections at level 0.01 for stuck and true-model starts, and all-stuck groups of four passing $\widehat R<1.01$. Here a stuck chain has true-block inclusion below 0.5.}\label{tab:bvs}
\centering\small
\begin{tabular}{lccccccc}
\toprule
design & certified & true/estimated & 2P error & FP $<$ floor & stuck cert. & oracle cert. & $\widehat R$ pass \\
 & FP error & FP error & (exact) & & & & (stuck) \\
\midrule
suppr., $p{=}20$ & $[18.3,46.4]$ & $[18.6,46.5]$ & $\le$0.016 & 6/6 & 72/72 & 0/24 & 18/18 \\
suppr., $p{=}200$ & $[77.0,112.2]$ & $[77.6,112.6]$$^\dagger$ & -- & 6/6 & 72/72 & 0/24 & 18/18 \\
decoy, $p{=}20$ & $[-0.7,14.9]$ & $[-0.6,15.0]$ & $\le$0.015 & 5/6 & 4/7 & 0/24 & 0/1 \\
decoy, $p{=}200$ & $[29.4,74.0]$ & $[30.1,74.6]$$^\dagger$ & -- & 6/6 & 39/54 & 0/24 & 2/10 \\
weak, $p{=}20$ & $[-0.2,-0.1]$ & $[-0.0,0.0]$ & $\le$0.008 & 0/3 & 0/0 & 0/12 & 0/0 \\
\bottomrule
\end{tabular}

\end{table*}

\subsection{Q2: Does the Witness Detect Stuck Chains?}\label{sec:q2}

We compared the per-chain test with the tilted and occupancy diagnostics and rank-normalised split-$\widehat R$ (Table~\ref{tab:silent}). The controls were 72 chains started at exact posterior draws in variable selection and 64 started at the planted permutation on 16 graphs at the generating model's temperature. None of the three witness diagnostics flagged a control. $\widehat R$ flagged one of 34 groups, counting undefined values in 12 frozen planted groups as no alarm.

\emph{Variable selection.} With exact region weights available, we labelled a chain wrong if its observed fraction of time in $C$ differed from the exact probability by more than 0.5. We started chains at the empty model, at prior draws or at the greedy solution. Among 36 groups in which every chain was wrong, $\widehat R$ (at either 1.01 or 1.05) and $R^\ast$ each flagged just one group. Applied to individual chains, the witness test rejected 119 of 152 wrong chains. It missed cases with a small score advantage for the witness. The TI-based occupancy diagnostic detected all 152. On the designs in Table~\ref{tab:bvs}, the per-chain test flagged 144 of 144 stuck suppressor chains and 43 of 61 stuck decoy chains. None of the 108 true-model starts was flagged, while 38 of 47 all-stuck groups passed $\widehat R$.

\begin{table}[t]
\caption{Diagnostics on stationary controls and on chains with known or reference-labelled occupancy. The upper block counts groups of four and the lower block counts individual chains. \emph{Detect} counts flags on wrong chains or all-wrong groups. \emph{Occ.-corr.} counts flags despite agreement with the reference occupancy. VS denotes variable selection. The two-phase (2P) occupancy diagnostic uses TI. $\Delta$ is the mean pairwise row-TV between chains' marginals (Section~\ref{sec:q3}) and $\Delta_{\rm iid}$ is its expectation for independent exact draws.}\label{tab:silent}
\centering\scriptsize
\setlength{\tabcolsep}{1.1pt}
\begin{tabular}{lccccc}
\toprule
 & \multicolumn{2}{c}{exact controls} & VS & \multicolumn{2}{c}{graph (window)} \\
\cmidrule(lr){2-3}\cmidrule(lr){4-4}\cmidrule(lr){5-6}
diagnostic & VS & graph & detect & occ.-corr. & detect \\
\midrule
$\widehat R\ge1.01$ & 1/18 & 0/16 & 1/36 & 5/59 & 8/55 \\
$\widehat R\ge1.05$ & 1/18 & 0/16 & 1/36 & 0/59 & 3/55 \\
$R^\ast\ge1.05$ & 1/18 & 0/16 & 1/36 & 11/59 & 14/55 \\
$\Delta/\Delta_{\rm iid}\ge1.5$ & -- & 0/16 & -- & 17/59 & 7/55 \\
\midrule
rigorous cert., $\lambda{=}0$ & 0/72 & 0/64 & 119/152 & 0/254 & 0/246 \\
TI-based tilted & 0/72 & 0/64 & 119/152 & 0/254 & 78/246 \\
2P occ.\ err.${}\ge0.5$ & 0/72 & 0/64 & 152/152 & 0/254 & 198/246 \\
\bottomrule
\end{tabular}

\end{table}

\emph{Graph alignment.} Shared trapping was especially apparent just above the transition. On 16 correlated Erd\H{o}s--R\'enyi pairs ($n=40,60$), we ran groups of four chains from random starts and from the witness at offsets $-0.1$, $+0.03$, $+0.08$ and $+0.15$ from the reference transition $\beta_c^{\rm ref}$. Windows around the planted permutation supplied the reference weights. Above the transition all four random-start chains were wrong in 41 groups. Of these, 39 passed $\widehat R$ at 1.01 and 32 also passed $R^\ast$. Across all four offsets, $\widehat R$ flagged 8 of 55 wrong groups at 1.01 and 3 at 1.05.

The rigorous per-chain test missed all 246 wrong graph chains, even though the floor detected standard-TI deficits above the transition on every instance with a successful witness search. The tilted diagnostic detected 78 of those chains and the occupancy diagnostic detected 198. All 48 occupancy misses came from the two instances where the witness search failed. None of the witness diagnostics flagged any of the 254 chains whose occupancy lay within 0.2 of the reference. Among 59 occupancy-correct groups, $\widehat R$, $R^\ast$ and the between-chain discrepancy ratio flagged 5, 11 and 17, respectively, mostly among slowly mixing witness starts (Figure~\ref{fig:silent}). Agreement on region occupancy leaves room for disagreement within a region. Appendix~\ref{app:alarm} describes a different regime where chains freeze in distinct states and $\widehat R$ readily detects disagreement.

\subsection{Q3: How Accurate Is the Correction?}\label{sec:q3}

In variable selection the two-phase estimate recovered enumerable log evidence to within 0.016 nats (Table~\ref{tab:bvs}). For alignment we used Monte Carlo references on four protein pairs and one synthetic pair, with up to 142 vertices. Such references can themselves fail, and agreement between two samplers does not by itself establish accuracy \citep{gorgi2026auditing}. Separate samplers provided the references, although the N.141 reference uses the same overlap coordinate as the estimator. We compared region weights and the posterior distributions of individual matches. For the latter, \emph{row-TV} is the TV distance between the estimated and reference distributions of a residue's partner, averaged over residues. The comparisons include random- and witness-started MH, annealed MH, parallel tempering (PT), Wang--Landau sampling in the score $S$, and umbrella sampling in overlap $k$ (Appendix~\ref{app:alarm}).

\begin{figure*}[t]
\centering
\includegraphics[width=0.94\textwidth]{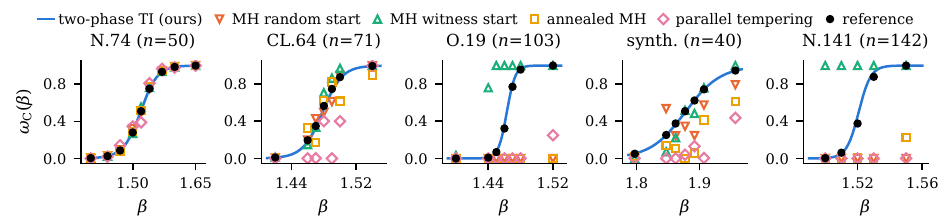}
\vspace{-2mm}
\caption{Estimated condensed-region probability on five alignment problems. Black points denote Monte Carlo references. The two-phase curve and band give the replicate mean and range. On O.19 and N.141, random- and witness-started MH give conflicting region weights around the transition. Errors for individual residue marginals appear in Figure~\ref{fig:gtfull}.}
\label{fig:gt}
\end{figure*}

On N.74, plain MH mixed and the methods agreed. On the harder problems, the local chains could give nearly opposite region weights depending on their starting point (Figure~\ref{fig:gt}). For each replicate we took the largest two-phase weight error over the reference grid, then averaged those maxima. Across the four smaller problems this average ranged from 0.015 to 0.043. On N.141 it was 0.076, about two reference standard errors there. The estimated transition on N.141 was 1.521, against 1.522 for the reference. Marginal errors were at most about 2.5 times the variation between reference replicates, while row-TV reached 0.91 for local MH or annealing (Table~\ref{tab:gt}).

Repeating the entire pipeline gave a more realistic measure of uncertainty than the within-run standard errors (Appendix~\ref{app:details}). Over three to five runs per problem, maximum weight errors ranged from 0.01 to 0.10 for $n\le103$ and from 0.02 to 0.19 on N.141. The largest absolute difference between an estimated transition and its reference was about 0.003. Halving the grid spacing changed the estimates by less than the run-to-run spread (Table~\ref{tab:mesh}).

The stronger baselines received $2^{29}$ proposals each. The pipeline could cost up to 1.23 times that number on the first attempt and up to 1.87 times as much with a retry. Its worst weight error across runs was 0.19, compared with 0.32 for direct stratified windows and at least 0.99 for PT and Wang--Landau. Extended-range Wang--Landau was the most accurate method on CL.64 and O.19 and matched the pipeline on N.74, but failed on the synthetic pair and in two of three N.141 runs. The screen also had exceptions. It passed 14 of 19 pipeline runs on the first attempt, yet the two least accurate runs ultimately passed and the three N.74 runs remained unresolved after retry.

\subsection{Q4: Does the Screen Catch Wrong Estimates?}\label{sec:q4}

\emph{Protein survey.} O.16 explains why we sometimes withhold an estimate. In our first analysis its diffuse-region chain stayed near overlap 2. A window profile put 97\% of the mass in a partially aligned basin near overlap 34, inside the same region (Figure~\ref{fig:profiles}). A residue match inferred from the trapped chain could therefore appear more or less probable simply because the chain missed that basin. In the one-seed survey of 22 pairs, eight passed, five showed intermediate basins and nine were unresolved (Table~\ref{tab:valid}). A second seed overturned three passes. After the allowed retry, B.44 regained a pass, bringing the released totals to six passes, five multi-phase outcomes and eleven unresolved pairs (Table~\ref{tab:released}).

\emph{Held-out synthetic pairs.} To measure the accuracy of the estimates the screen returns, we froze the pipeline, comparators, analysis and success criteria before running 40 new pairs (Appendix~\ref{app:r15p1}). There were ten pairs in each of four families. Two were single-component control families. The other two had a hidden partially aligned region. We ran the pipeline twice per pair. At each $\beta\in\{1.0,1.1,\ldots,1.9\}$, we estimated $a(\beta)$, the posterior expected fraction of correctly matched vertices. We scored each run by its largest absolute deviation $e$ from a window reference across those temperatures. A returned estimate with $e>0.05$ counts as a false pass.

\begin{table}[t]
\caption{Accuracy and coverage on 40 held-out synthetic pairs. The pipeline contributes two runs per pair and each comparator contributes one. False passes are counted among returned estimates only, at error tolerance 0.05. The last column is the 90th percentile of $e$ among returns. The stricter settings reduce the window check's logit tolerance from 1 to $t$.}\label{tab:p1}
\centering\small\setlength{\tabcolsep}{3pt}
\begin{tabular}{lccc}
\toprule
operating point & returned & false passes & $e$, 90\% \\
\midrule
no screen & 80/80 & 48/80 & 0.40 \\
released screen (primary) & 48/80 & 16/48 & 0.12 \\
stricter window, $t{=}0.5$ & 36/80 & 9/36 & 0.08 \\
stricter window, $t{=}0.25$ & 16/80 & 2/16 & 0.07 \\
\midrule
Wang--Landau, matched & 40/40 & 36/40 & 0.97 \\
witness PT, matched & 40/40 & 39/40 & 0.97 \\
\bottomrule
\end{tabular}

\end{table}

Without screening, 48 of 80 runs exceeded the error tolerance. The released screen withheld 32 runs, all of which exceeded it. Of the 48 runs it returned, 16 still exceeded the tolerance (Table~\ref{tab:p1}). Thus coverage was 60\% and the error rate among returns was 33\%. The preregistered criterion required that error rate to be at most 10\% and at most half the unscreened rate. The observed 33\% exceeded both thresholds, although all 40 control runs were returned. In the hidden-middle families, all eight returned runs were inaccurate. A stricter window check reduced errors further at the cost of more abstentions.

The pipeline met the separate criterion comparing the 90th percentile of the error at matched proposal budgets. For the 48 returns from 27 pairs, it was 0.12, versus 0.97 for both Wang--Landau and witness-seeded PT when paired on those same instances. With a two-seed agreement rule, Wang--Landau returned 20 of 40 estimates and PT returned 11. Of those returns, 19 and 11 exceeded tolerance, respectively (Appendix~\ref{app:r15p1}). These figures measure performance at the specified budgets against Monte Carlo references. We retained all 40 pairs, including 22 whose maximum reference standard error exceeded 0.02, most from the hidden-middle families. The held-out evaluation used synthetic pairs only.

\section{RELATED WORK}\label{sec:related}

The overlap profile is related to the Franz--Parisi potential \citep{franz1995recipes,bandeira2022franz}. Umbrella and flat-histogram methods encourage sampling across selected coordinates \citep{torrie1977nonphysical,berg1992multicanonical,wang2001efficient,bornn2013adaptive,dinner2020stratification}. Regional TI instead estimates each region's mass from a reference, as in anchored free-energy calculations \citep{frenkel1984new}. Stacking chooses weights for predictive performance \citep{yao2022stacking}, while mode-jumping methods seek transitions between modes \citep{pompe2020framework}.

Sequential Monte Carlo (SMC) is a practical alternative. \citet{schafer2013binary} adapt proposals to dependence among predictor inclusions. \citet{jun2017sequential} use a sequential construction for their graph-matching model. In Bayesian graph alignment, increasing the number of SMC particles alone did not resolve disagreement with a parallel-tempering reference, whereas additional rejuvenation helped \citep{gorgi2026auditing}. Neither application here requires local MCMC. The witness offers a separate benefit when evidence is the quantity of interest: it can check any estimate of the same normaliser. Our PT comparison concerns one ladder and budget, and we did not benchmark SMC.

Starting chains at several discovered modes can reveal trapping. In a post hoc analysis of the saved chains of Section~\ref{sec:q2}, on the 14 synthetic graphs where search found the planted alignment, random- and witness-started groups differed in occupancy by more than 0.5 in 53 of 56 instance--temperature settings. In 30 of those 53, each group separately passed $\widehat R<1.01$. The disagreement reveals sensitivity to the start but not which group is right. Giving the groups equal weight produced a median occupancy error of 0.49, whereas the two-phase weight had median error below 0.001 and maximum 0.035 on the same settings (Appendix~\ref{app:alarm}).

\section{LIMITATIONS AND CONCLUSION}\label{sec:concl}

A feasible witness can certify an evidence deficit even when the correction abstains. Finding a useful witness can itself be difficult. On the five reference problems four search restarts cost roughly $2^{23.2}$--$2^{25.2}$ proposals (Table~\ref{tab:cost}). In the synthetic graph study, increasing the search budget after an initial analysis reduced failures from eight of 16 instances to two (Appendix~\ref{app:alarm}). A weak witness can also give a poor overlap coordinate. At fixed protein TI estimates, perturbing each witness by one random transposition reduced two-seed certifications from 12 pairs to 10 (Appendix~\ref{app:sensitivity}).

Regional TI gave accurate weights when the split separated the main basins and the chains explored each region. On the held-out hidden-middle families every returned estimate exceeded the error tolerance. A finer partition could represent additional basins, but the present screen offers no assurance that it has found them all. For proteins, references extend to 142 residues. The exploratory structural findings in Appendix~\ref{app:valid} need evaluation on independently selected pairs.

\subsection*{Code and Data}
Code, data and saved results are available at \url{https://github.com/Mirsohi/Graph-Alignment}, in the folder \texttt{certify-silent-mcmc}. File paths given in the appendices are relative to its \texttt{v3} subfolder.

\subsection*{AI Use Statement}
Generative AI tools assisted with language editing, literature search, experiment code and checking mathematical arguments; the authors verified all results and take full responsibility for the paper.

\bibliographystyle{unsrtnat}
\bibliography{refs}

\clearpage
\onecolumn
\raggedbottom
\appendix
\section{Proofs}\label{app:proofs}

\begin{lemma}[Edge-channel likelihood]
Assume $p_{ab}>0$ for all four channel probabilities. Let $A$ be any random loopless graph and $\pi^\star\sim\Unif(\Sn)$ independent of $A$. Suppose each pair is corrupted independently, with $P(B_{\pi^\star(i)\pi^\star(j)}=b\mid A_{ij}=a)=p_{ab}$. Then $p(\pi^\star=\pi\mid A,B)=\mu_\beta(\pi)$ with $\beta=\log\frac{p_{11}p_{00}}{p_{10}p_{01}}$. For symmetric flips with probability $q$, $\beta=2\log\frac{1-q}{q}$.
\end{lemma}

\begin{proof}
Let $N=\binom n2$, $e_A=\sum_{i<j}A_{ij}$ and $e_B=\sum_{i<j}B_{ij}$. For a candidate $\pi$, the pair counts are $n_{11}=S(\pi)$, $n_{10}=e_A-S$, $n_{01}=e_B-S$ and $n_{00}=N-e_A-e_B+S$. Hence $\log p(B\mid A,\pi)=\sum_{a,b}n_{ab}\log p_{ab}=c(A,B;p)+S(\pi)\log\frac{p_{11}p_{00}}{p_{10}p_{01}}$. A uniform prior and Bayes' rule give the claim.
\end{proof}

\textbf{Evidence of an edge channel.} Averaging over the uniform prior gives $p(B\mid A)=\frac1{n!}\sum_\pi p(B\mid A,\pi)$, so
\[
\log p(B\mid A)=c(A,B;p)-\log n!+\Lambda(\beta),\qquad \beta=\log\tfrac{p_{11}p_{00}}{p_{10}p_{01}}.
\]
Every channel $p$ with the same log-odds $\beta$ shares $\Lambda(\beta)$ and differs only through the data constant $c(A,B;p)$. An error in an estimate of $\Lambda(\beta)$ is therefore the same error in the log evidence of each of these models. In particular, a certified deficit of $\hat\Lambda(\beta)$ (Section~\ref{sec:q1}) is a certified deficit of each of these log evidences.

\begin{proof}[Proof of Theorem~\ref{thm:witness}]
On $\{\ell\le s\}$ and for $\lambda\le1$, $L=L^\lambda L^{1-\lambda}\le L^\lambda e^{(1-\lambda)s}$. Summing against $\rho$ gives $\sum_{\ell\le s}\rho L\le e^{\Lambda_s(\lambda)+(1-\lambda)s}$. Divide by $Z\ge\rho(w)L(w)$, or use the mass of any specified set $W$ as a lower bound on $Z$. For a distribution $q$ on $\{\rho>0\}$, Jensen's inequality gives $\log Z\ge\log\E_q[\rho L/q]\ge\E_q(\ell+\log\rho)+H(q)$, with equality if and only if $q=\mu$. The gap is ${\rm KL}(q\,\|\,\mu)$, which is the Gibbs variational principle. The same argument with $L^\lambda$ gives $\Lambda(\lambda)\ge\E_q(\lambda\ell+\log\rho)+H(q)$, with gap ${\rm KL}(q\,\|\,\mu_\lambda)$.
\end{proof}

\begin{corollary}[Witness floor]\label{cor:floor}
$\Lambda(\lambda)\ge\lambda\ell(w)+\log\rho(w)$ for all $\lambda\in[0,1]$. For the computable full-normaliser version, suppose the diagnostic uses $\tilde\Lambda=\max\{\hat\Lambda,\lambda\ell(w)+\log\rho(w)\}$. Then a chain whose best retained $\ell$ is at least $\ell(w)$ cannot give $U(M)<1$ in that diagnostic.
\end{corollary}

\begin{proof}
Keep only the term $x=w$ in $\Lambda(\lambda)=\log\sum_x\rho L^\lambda$. For the last claim, with $\tilde\Lambda$ the exponent in the full-normaliser diagnostic at $s=M$ is at least $(1-\lambda)(M-\ell(w))$. This is non-negative when $M\ge\ell(w)$.
\end{proof}

\begin{corollary}[Dependence-robust test]\label{cor:test}
Let $X_1,\dots,X_T$ be draws with arbitrary dependence and $M=\max_t\ell(X_t)$. Let $U(m)=\exp\{\Lambda(\lambda)+(1-\lambda)m-\ell(w)-\log\rho(w)\}$ be the full-normaliser upper bound, where $(w,\lambda)$ may be chosen after seeing the draws. If at least one $X_t\sim\mu$, then $P(U(M)\le\alpha)\le\alpha$. For the law $\nu$ of any draw, $\TV(\nu,\mu)\ge\nu(\ell\le s)-U(s)$.
\end{corollary}

\begin{proof}
Under the null, let $X_{t_0}\sim\mu$. Then $P(M\le m)\le\mu(\ell\le m)\le U_{w,\lambda}(m)$ for all $(w,\lambda)$ simultaneously, so the bound also holds for the data-dependent minimiser. $F_M(M)$ is super-uniform for every real random variable $M$, which gives $P(U(M)\le\alpha)\le P(F_M(M)\le\alpha)\le\alpha$. For TV, $\TV(\nu,\mu)\ge\nu(\ell\le s)-\mu(\ell\le s)$.
\end{proof}

\textbf{Replicates and the sampling law.} Suppose $K$ independent chains have the same marginal law $\nu_t$ at time $t$ and all lie in $D$. A one-sided Clopper--Pearson bound then gives $\nu_t(D)\ge\alpha^{1/K}$ with confidence $1-\alpha$. For example, $\alpha^{1/K}=0.47$ for $K=4$ and $\alpha=0.05$. Hence $\TV(\nu_t,\mu)\ge\alpha^{1/K}-\mu(D)$.

\begin{proposition}[Consistency and discretisation bracket]\label{prop:cons}
(i) For permutations take $n\ge4$ and integer $2\le k_0\le n-2$. Both random-transposition restrictions are irreducible and the transposition ball lies in $C$. For capped variable selection, take $1\le |w|\le c$, $0<h<1$, and $C=\{\gamma:\gamma\supseteq w,\ |\gamma|\le c\}$. Both restrictions of the add/delete/swap chain are irreducible on their support. Fix the witness and split, and let all chain lengths, including those for the nested anchor, go to infinity at a fixed grid, and then let the mesh go to zero. The plug-in weights, marginals and evidence then converge almost surely. For simultaneous refinement, it suffices that the anchor, the conditional marginals at the reported temperatures, and the quadrature estimates converge almost surely. For the latter, require $\sum_i b_i|\hat f_i-f_i|\to0$, with trapezoid weights $b_i$ and exact restricted means $f_i=F_R'(\lambda_i)$. (ii) Since $F_R''=\mathrm{Var}_{\mu_\lambda(\cdot|R)}\ell\ge0$, the left and right Riemann sums of the exact restricted means bracket $F_R(\lambda_m)-F_R(\lambda_0)$. The width of the bracket is at most $\max_i\delta_i\{F_R'(\lambda_m)-F_R'(\lambda_0)\}$.
\end{proposition}

Part (ii) held in all 8 exact cases with $n\le10$ (Appendix~\ref{app:exact}).

\begin{proof}[Proof of Proposition~\ref{prop:cons}]
\emph{$C$ is irreducible.} From $\pi\in C$, pick $i$ with $\pi(i)\neq w(i)$ and swap $i$ with the position $j$ that holds $w(i)$. Position $i$ becomes an agreement. Position $j$ was not an agreement, since it held $w(i)\neq w(j)$. So $k$ increases, and iterating reaches $w$ through states with non-decreasing $k$. The reversed path also stays in $C$.

\emph{$D$ is irreducible for $k_0\ge2$.}
\begin{itemize}\setlength{\itemsep}{0pt}
\item Swapping an agreeing position with a non-agreeing one lowers $k$ by exactly one. So every $\pi\in D$ reaches the derangements of $w$ monotonically.
\item Between two derangements $\pi$ and $\sigma$, process the positions in turn, and swap position $i$ with the position that holds $\sigma(i)$. This never creates an agreement at $i$, because $\sigma(i)\ne w(i)$. It creates at most one agreement, at the partner $m$. If it does, process $m$ next. Its partner $j$ then receives $w(m)\neq w(j)$, so $j$ does not become an agreement.
\item Hence the path stays in $\{k\le1\}\subset D$.
\end{itemize}

\emph{Variable selection.} From any model in $C$, delete predictors outside $w$ until only $w$ remains. From a model in $D$, delete all predictors to reach the empty model. Neither path leaves its region or exceeds the cap. Each deletion and its reverse have positive proposal and acceptance probabilities on the supported states, so the paths connect each region.

\emph{Consistency.} By irreducibility and the ergodic theorem, each $\hat\E_{\mu_\lambda(\cdot|R)}\ell$ and each nested fraction converge almost surely at a fixed grid. The integration error has two parts. The first is the trapezoid error of the exact means, which vanishes as the mesh $\delta_{\max}\to0$ because $F_R'$ is continuous and monotone. The sampling contribution is bounded by $\sum_i b_i|\hat f_i-f_i|$. Each grid point receives half the width of each adjacent interval. Taking chain lengths to infinity first and then refining the grid (the iterated limit) gives almost-sure convergence. The same bound applies along a simultaneous refinement schedule. The restricted chains are finite-state and irreducible. They are aperiodic when some proposal from some state is rejected. This holds for every restricted region with a non-empty boundary, and at every $\lambda>0$ when $\ell$ is not constant. The unrestricted transposition chain at $\lambda=0$ is periodic, because transpositions change the parity of the permutation. In general one may use the lazy kernel $(P+I)/2$, which leaves time averages consistent. Aperiodic finite-state chains are uniformly ergodic, with constants that are uniform over the compact grid range. Let $T_m$ be the chain length per point when the grid has $m$ points. A Hoeffding-type inequality for uniformly ergodic chains, combined with Borel--Cantelli, gives the simultaneous condition whenever $m\exp(-\kappa T_m\epsilon^2)$ is summable in $m$ for every $\epsilon>0$. The anchors are exact, except for the nested fraction $\mu_{\beta_{\rm hi}}(W\mid C)$, which is a product of consistent ergodic averages.

\emph{Bracket.} We have $F_R'(\lambda)=\E_{\mu_\lambda(\cdot|R)}\ell$ and $F_R''(\lambda)=\mathrm{Var}_{\mu_\lambda(\cdot|R)}\ell\ge0$, so $F_R'$ is non-decreasing. For a monotone integrand, $\delta_if(\lambda_i)\le\int_{\lambda_i}^{\lambda_{i+1}}f\le \delta_if(\lambda_{i+1})$. Summing gives the bracket. Its width is $\sum_i\delta_i(f(\lambda_{i+1})-f(\lambda_i))\le \delta_{\max}(f(\lambda_m)-f(\lambda_0))$.
\end{proof}

\begin{proof}[Proof of Proposition~\ref{prop:anatomy}]
Let $\hat f(u)=\E_{\mu_u(\cdot|D)}\ell=F_D'(u)$, and use the exact anchor $\Lambda(0)=\log\rho(\mathcal X)$. The TI limit is then $\hat\Lambda(\lambda)=\Lambda(0)+F_D(\lambda)-F_D(0)=F_D(\lambda)+c_D$, because $F_D(0)=\log\rho(D)$ and $c_D=\log\rho(\mathcal X)-\log\rho(D)=-\log\mu_0(D)$. Then ${\rm Err}=\log(e^{F_C}+e^{F_D})-F_D-c_D=\log(1+e^{F_C-F_D})-c_D$, which is (a). For the gap, ${\rm Err}-{\rm Err}_{\rm cert}=\Lambda-\lambda\ell(w)-\log\rho(w)=-\log\mu_\lambda(w)$, because $\mu_\lambda(w)=\rho(w)L(w)^\lambda e^{-\Lambda}$. Writing $\mu_\lambda(w)=\mu_\lambda(w\mid C)\,\mu_\lambda(C)$ gives $s_C-\log\mu_\lambda(C)$. The gap is non-negative by Corollary~\ref{cor:floor}. For a set $W$ the same computation gives $-\log\mu_\lambda(W)$. For a distribution $q$ the gap is ${\rm KL}(q\,\|\,\mu_\lambda)$, as in the proof of Theorem~\ref{thm:witness}. This proves (b). Next, ${\rm Err}_{\rm cert}>0$ if and only if $\hat\Lambda<\lambda\ell(w)+\log\rho(w)$, that is, $F_D+c_D<\lambda\ell(w)+\log\rho(w)$. This is (c).

For (d), let $f(u)=u\ell(w)+\log\rho(w)-F_D(u)-c_D$ be the certified error of the idealised run at $u$. Where $F_C\le F_D$, we have $f\le u\ell(w)+\log\rho(w)-F_C(u)-c_D=-s_C(u)-c_D\le0$, since $w\in C$. Next, $f''=-F_D''=-\mathrm{Var}_{\mu_u(\cdot|D)}\ell\le0$. So $f$ is concave and lies below each of its tangents. At $\lambda_c$, $f(\lambda_c)=-s_C(\lambda_c)-c_D$ and $f'(\lambda_c)=\ell(w)-\E_{\mu_{\lambda_c}(\cdot|D)}\ell$. The tangent at $\lambda_c$ gives $f(\lambda)\le-s_C(\lambda_c)-c_D+(\lambda-\lambda_c)f'(\lambda_c)$. Hence $f(\lambda)>0$ requires $f'(\lambda_c)>0$ and $\lambda-\lambda_c>\delta$. Conversely, let $\lambda_{\rm det}>\lambda_c$ be the first point with $f(\lambda_{\rm det})=0$ and $f'(\lambda_{\rm det})>0$. The tangent at $\lambda_{\rm det}$, evaluated at $\lambda_c$, gives $-s_C(\lambda_c)-c_D\le-f'(\lambda_{\rm det})(\lambda_{\rm det}-\lambda_c)$. Therefore
\[
\delta\;\le\;\lambda_{\rm det}-\lambda_c\;\le\;\frac{s_C(\lambda_c)+c_D}{\ell(w)-\E_{\mu_{\lambda_{\rm det}}(\cdot|D)}\ell}.
\]
The two bounds differ only through the increase of the stuck branch's mean log-likelihood between $\lambda_c$ and $\lambda_{\rm det}$.
\end{proof}

\textbf{Remarks on Proposition~\ref{prop:anatomy}.}
(i) The gap ${\rm Err}-{\rm Err}_{\rm cert}=\Lambda-\lambda\ell(w)-\log\rho(w)$ is an identity that holds for any TI output. The expressions involving $F_D+c_D$ in (a), (c) and (d) describe the idealised trapped run.
(ii) Suppose the TI chains visit $C$ occasionally, with $C$-occupancy $a_u$ at point $u$ of the path. Assume the sampled conditional means in both visited regions equal their population values. Suppose also that $0\le a_u\le\mu_u(C)$ and $\E_{\mu_u|C}\ell\ge\E_{\mu_u|D}\ell$ along the path. Then the TI integrand lies between $F_D'$ and $\Lambda'$, so $\hat\Lambda$ lies between $F_D+c_D$ and $\Lambda$. Condition (c) then still characterises detection, with $\hat\Lambda$ in place of $F_D+c_D$.
(iii) For a set $W\subseteq C$, the floor becomes $F_W(\lambda)=\log\sum_{x\in W}\rho L^\lambda\le F_C(\lambda)$, and $s_C$ in (b) becomes $F_C-F_W=-\log\mu_\lambda(W\mid C)\ge0$. For permutations, with $W$ the transposition ball and $k_0\le n-2$, $F_W$ is an exact sum of $1+\binom n2$ terms. For a set $W$ of distinct configurations, the gain over the best single term is $\log\sum_{x\in W}\rho L^\lambda-\max_{x\in W}\log\rho L^\lambda\le\log|W|$. A few extra optimised configurations therefore add little. Capturing more mass needs a large structured set with an exactly computable floor (Appendix~\ref{app:r15cert}).
(iv) For permutations under counting measure, let $\bar S_D$ be the uniform mean of $S$ in $D$. Jensen's inequality gives $F_D(\beta)\ge\log|D|+\beta\bar S_D$. By (c), detection requires $\beta\{S(w)-\bar S_D\}>\log|D|+c_D=\log n!$. At the crossing $F_D=F_C=\beta_c S(w)+s_C(\beta_c)$, hence $\beta_c\{S(w)-\bar S_D\}\ge\log|D|-s_C(\beta_c)$. The shortfall in the necessary Jensen condition there is at most $s_C(\beta_c)+c_D$. The subsequent delay is bounded below as in (d). For the per-chain test the observed maximum matters directly. With counting measure, rejection at level $\alpha$ requires $\beta\{S(w)-\max_t S(X_t)\}\ge\log n!+\log(1/\alpha)$.

\textbf{Numerical check.} We use the 12 exact strong-signal variable-selection instances ($p=20$). There the true FP-TI error ranges from $-0.6$ to $46.5$ nats, and the gap ${\rm Err}-{\rm Err}_{\rm cert}$ ranges from 0.06 to 0.38 nats. We evaluated the decomposition $s_C-\log\mu_\lambda(C)$ of (b) with the two-phase estimates of $F_C$ and $F_D$. It reproduces each gap to within 0.02 nats. In most instances the second term is negligible. In one decoy instance, $F_D$ lies only 1.3 nats below $F_C$, and the second term contributes 0.24 of the 0.34-nat gap (\texttt{results/d1\_check.json}).

\begin{proposition}[Bottleneck in the witness overlap]\label{prop:bottleneck}
For $n\ge4$ and integer $2\le k_0\le n-2$, let $P$ be random-transposition Metropolis for $\mu_\beta$ on $\Sn$. Let $p_j=\mu_\beta(k=j)$, $D=\{k<k_0\}$ and $C=\{k\ge k_0\}$. Let $Q(D,C)=\sum_{x\in D}\mu(x)P(x,C)$ be the stationary probability flow from $D$ to $C$, and $\tau_C$ the first time the chain enters $C$. Then the following hold.
\begin{itemize}\setlength{\itemsep}{0pt}
\item[(i)] $Q(D,C)\le\frac{2(n-k_0+2)}{n(n-1)}(p_{k_0-2}+p_{k_0-1})$.
\item[(ii)] $Q(C,D)=Q(D,C)\le\frac{2(k_0+1)}{n}(p_{k_0}+p_{k_0+1})$.
\item[(iii)] From $\mu(\cdot|D)$, $P(\tau_C\le t)\le t\,Q(D,C)/\mu(D)$.
\item[(iv)] The stationary expected number of up-crossings of level $k_0$ in $T$ steps equals $T\,Q(D,C)$.
\end{itemize}
\end{proposition}

\begin{proof}
(i) Only states with $k\in\{k_0-2,k_0-1\}$ can enter $C$ in one step. A transposition $(u\,v)$ increases $k$ only if $\pi(v)=w(u)$ or $\pi(u)=w(v)$. For each non-agreeing $u$ there is exactly one such $v$. So at most $n-k$ pairs increase $k$, and each is proposed with probability $2/(n(n-1))$.

(ii) Every decreasing pair contains an agreeing position, so there are at most $k(n-1)$ such pairs. Reversibility gives $Q(C,D)=Q(D,C)$.

(iii) Let $\nu_s(x)=P(X_s=x,\tau_C>s)$. By induction, $\nu_s\le\mu(\cdot|D)$ pointwise on $D$, because $\mu$ is stationary and killing only removes mass. Then $P(\tau_C\le t)=\sum_{s<t}\sum_{x\in D}\nu_s(x)P(x,C)$.

(iv) This follows from linearity of expectation under stationarity.
\end{proof}

\textbf{Related diagnostics and evidence bounds.} Nested $\widehat R$ groups short chains by initialisation \citep{margossian2025nested}, and local $\widehat R$ compares distributions at thresholds \citep{moins2025local}. Both can expose heterogeneity in the draws. Neither provides the missing normalising constant when all starts miss a region. The thermodynamic variational objective also relates evidence bounds to TI through the monotonicity of expectations along a geometric path \citep{masrani2019tvo}. Our left and right sums bracket integrals of exact regional means. Sampled means add Monte Carlo error. Related approaches use reference samples \citep{grosse2015sandwiching,grosse2016measuring,cusumano2017aide}, independence-based discrepancy tests \citep{yang2018goodness}, or meeting times \citep{biswas2019estimating,jacob2020unbiased}. Bridge, annealed importance and nested sampling estimate normalisers by other routes \citep{bennett1976efficient,meng1996simulating,neal2001annealed,delmoral2006sequential,skilling2006nested}. Performance of tempered MCMC depends on its ladder and target \citep{swendsen1986replica,geyer1991markov,earl2005parallel,woodard2009torpid,woodard2009conditions}. For quadrature error see \citep{calderhead2009estimating,friel2014improving}; for asymptotic obstructions to local exploration see \citep{jerrum1992large,benarous2020free,bandeira2023free,chen2025almost,gamarnik2022sparse,wu2022settling,ganassali2021impossibility,du2025algorithmic,gorgi2026goodscores}.

\section{Exact checks}\label{app:exact}

For $n\le10$, enumeration gives the mass of every region exactly. Table~\ref{tab:exact} uses these values to check the anchors, the restricted integrals and their recombination. At this size the dips in the overlap profile are only 2--4 nats deep, so agreement with enumeration tests the calculation under modest barriers. Table~\ref{tab:nested} isolates the estimated component of the high-$\beta$ anchor. At the smaller inverse temperatures used in this check, $\mu_{\beta|C}(W)$ can be small enough to require three nested levels. No estimated fraction required the numerical floor.

\textbf{Riemann bracket (Proposition~\ref{prop:cons}(ii)).} We computed exact restricted means by enumeration for $n=9,10$, $\beta\in[0,3]$, steps 0.05 and 0.2, and both regions $C$ and $D$. In all 8 cases the exact $F_R(3)-F_R(0)$ lies inside the bracket, and the trapezoid error is below 0.008 nats.

\begin{table}[H]\centering\small
\caption{Two-phase estimator vs exact enumeration ($n=9,10$; $\beta\in[0,6]$; $k_0=\lfloor n/2\rfloor$).}\label{tab:exact}
\begin{tabular}{lrrrrrr}
\toprule
instance & err $\log Z$ & err $F_C$ & err $\wC$ & $\beta_c$ exact & $\beta_c$ est. & $\mu_{6|C}(W)$ \\
\midrule
n9 s3 & 0.006 & 0.007 & 0.0043 & 2.080 & 2.083 & 0.749 \\
n9 s4 & 0.011 & 0.014 & 0.0023 & 3.468 & 3.470 & 0.990 \\
n10 s5 & 0.008 & 0.025 & 0.0069 & 2.860 & 2.869 & 0.997 \\
n10 s6 & 0.010 & 0.022 & 0.0034 & 1.734 & 1.732 & 1.000 \\
\bottomrule
\end{tabular}

\end{table}

\begin{table}[H]\centering\small
\caption{Nested multilevel reference vs exact enumeration ($n=10$; 5 independent runs of $2^{18}$ steps per level).}\label{tab:nested}
\begin{tabular}{lrrrrr}
\toprule
instance, $\beta$ & exact $\log\mu_{\beta|C}(W)$ & estimate (mean) & SD (5 runs) & reported SE & levels \\
\midrule
n10 s5, 0.5 & $-3.946$ & $-3.945$ & 0.048 & 0.036 & 3 \\
n10 s5, 1.0 & $-2.453$ & $-2.473$ & 0.047 & 0.035 & 2 \\
n10 s5, 2.0 & $-0.587$ & $-0.591$ & 0.022 & 0.027 & 1 \\
n10 s5, 4.0 & $-0.025$ & $-0.020$ & 0.013 & 0.012 & 1 \\
n10 s6, 0.5 & $-3.566$ & $-3.556$ & 0.015 & 0.031 & 3 \\
n10 s6, 1.0 & $-1.681$ & $-1.679$ & 0.025 & 0.032 & 1 \\
n10 s6, 2.0 & $-0.131$ & $-0.134$ & 0.007 & 0.011 & 1 \\
n10 s6, 4.0 & $-0.001$ & $-0.001$ & 0.000 & 0.001 & 1 \\
n10 s7, 0.5 & $-3.976$ & $-3.967$ & 0.024 & 0.033 & 3 \\
n10 s7, 1.0 & $-2.466$ & $-2.460$ & 0.032 & 0.032 & 2 \\
n10 s7, 2.0 & $-0.570$ & $-0.570$ & 0.013 & 0.020 & 1 \\
n10 s7, 4.0 & $-0.033$ & $-0.031$ & 0.004 & 0.003 & 1 \\
\bottomrule
\end{tabular}

\end{table}

\section{Screen: validity rules on all 22 pairs}\label{app:valid}

\begin{table}[H]
\caption{Validity rules, evaluated at $\hat\beta_c$ and fixed after observing O.16.}\label{tab:rules}
\centering\small
\begin{tabular}{p{0.3\columnwidth}p{0.64\columnwidth}}
\toprule
rule & passes if\\
\midrule
edge occupancy & $<1\%$ of restricted draws at $k=k_0-1$ in $D$ and at $k=k_0$ in $C$\\
$D$ two-start & start at $k_0-1$ vs.\ random start: $|\Delta\bar S|<3\,\mathrm{SE}+2$ and $|\Delta\bar k|<0.05n$\\
$C$ two-start & start at $k_0+1$ vs.\ $w$: same tolerances\\
window profile & $|\operatorname{logit}\mu_{\rm win}(C)-\operatorname{logit}\hat\wC|<1$, i.e.\ $\mu_{\rm win}(C)\in[0.27,0.73]$ at $\hat\beta_c$\\
middle basin & no basin of mass $>5\%$ with peak in $(0.1n,\,k_0+0.05n)$\\
\bottomrule
\end{tabular}
\end{table}

Table~\ref{tab:valid} reports diagnostics at each pair's two-phase $\hat\beta_c$, with $k_0=\operatorname{round}(0.3n)$. The first is the maximum edge occupancy of the restricted chains, that is, the larger fraction at the two single levels in Table~\ref{tab:rules}. Proposition~\ref{prop:bottleneck} uses two levels per side because a transposition can change overlap by two. The second is the \emph{melt test}, which is the survey's form of the $D$ two-start rule. It is the difference in mean score $S$ between $D$-restricted chains started partially aligned and chains started at random. The table also gives the window estimate $\mu_{\rm win}(k\ge k_0)$, which should be about 0.5. It uses $2^{21}$ steps per window, and $2^{22}$ for inconclusive pairs. The last column lists the overlap-profile basins with more than 1\% of the mass. At $n\approx200$ the window profile is noisy. For AdK crystal, three seeds at $2^{21}$ gave 0.99, 0.38 and 0.09, and $2^{22}$ gave 0.51--0.65. We therefore treat as failures only large discrepancies that are consistent across seeds, or a failed edge or melt test.

The status column has four values. A pair can pass, or pass on the second window pass (marked $\ast$). It is \emph{multi-phase} only with affirmative evidence of an additional basin, meaning a basin with more than 5\% of the mass whose peak is in $(0.1n,k_0+0.05n)$. The released rule scans the unsmoothed log profile over finite overlap levels, alternating peaks and intervening minima after a drop or rise of at least two nats. Basin mass is summed between successive dividing minima. An edge or melt failure need not accompany a middle basin: N.185 and IL.55 pass both in the survey. The released checks also found $C$ two-start or window discrepancies on these pairs. Otherwise it is \emph{unresolved}, and the failing rule is given (W for window, 2C for $C$ two-start). These are \emph{historical survey labels} from one seed. A dagger marks the three survey passes that fail one rule on the fresh-seed repeat. They are therefore unresolved under the released two-seed rule. Table~\ref{tab:released} gives the status of all 22 pairs under the released pipeline. Two passing pairs lie near the window tolerance. These are N.139, with $\mu_{\rm win}=0.10$ at $2^{21}$ and 0.28 at $2^{22}$, and O.17, with 0.36.

\begin{table}[H]\centering\scriptsize
\caption{Validity diagnostics at the two-phase $\hat\beta_c$ in the one-seed survey. The status column gives historical survey labels. $^\dagger$Survey pass that fails on the fresh-seed repeat (released status in Table~\ref{tab:released}).}\label{tab:valid}
\begin{tabular}{lrrrrrrrl}
\toprule
pair & $n$ & $\hat\beta_c$ & edge & melt $\Delta S$ & $\mu_{\rm win}(C)$ ($2^{21}$) & ($2^{22}$) & basins $(k,\text{mass})$ & survey label (historical) \\
\midrule
O.16 & 154 & 1.216 & 0.330 & 27.3 & 0.02 & -- & (1,0.03), (34,0.97) & multi-phase \\
N.185 & 160 & 1.345 & 0.000 & 0.1 & 0.51 & -- & (1,0.45), (48,0.09), (104,0.46) & multi-phase \\
N.75 & 207 & 1.393 & 0.000 & 0.4 & 0.03 & 0.19 & (0,0.97), (150,0.03) & unresolved (W) \\
B.44 & 185 & 1.441 & 0.000 & 0.1 & 0.56 & -- & (1,0.44), (118,0.56) & pass$^\dagger$ \\
O.19 & 103 & 1.463 & 0.000 & 0.4 & 0.53 & -- & (1,0.47), (82,0.52) & pass \\
CL.64 & 71 & 1.477 & 0.001 & 0.2 & 0.48 & -- & (1,0.52), (41,0.48) & pass \\
N.74 & 50 & 1.520 & 0.009 & 0.0 & 0.50 & -- & (1,1.00) & pass$^\dagger$ \\
N.141 & 142 & 1.521 & 0.000 & 0.2 & 0.45 & -- & (1,0.55), (108,0.45) & pass \\
N.261 & 181 & 1.526 & 0.000 & 0.4 & 0.83 & 0.76 & (0,0.17), (134,0.83) & unresolved (W) \\
ID.55 & 183 & 1.570 & 0.000 & 0.1 & 0.45 & -- & (1,0.55), (106,0.45) & unresolved (2C) \\
N.271 & 235 & 1.573 & 0.000 & 0.2 & 0.04 & 0.12 & (1,0.96), (122,0.04) & unresolved (W) \\
N.217 & 202 & 1.584 & 0.000 & 0.4 & 0.65 & -- & (1,0.34), (128,0.66) & pass$^\dagger$ \\
B.38 & 210 & 1.608 & 0.000 & 0.3 & 0.38 & -- & (0,0.62), (166,0.38) & unresolved (2C) \\
N.139 & 224 & 1.618 & 0.000 & 0.5 & 0.10 & 0.28 & (1,0.90), (170,0.10) & pass$^\ast$ \\
O.17 & 124 & 1.648 & 0.000 & 0.8 & 0.36 & -- & (1,0.64), (80,0.36) & pass \\
IL.55 & 238 & 1.651 & 0.000 & 0.8 & 0.10 & -- & (1,0.02), (58,0.98) & multi-phase \\
N.288 & 239 & 1.657 & 0.000 & 0.5 & 0.11 & 0.93 & (0,0.89), (165,0.11) & unresolved (W) \\
CD.21 & 233 & 1.721 & 0.000 & 1.9 & 0.81 & 0.89 & (1,0.15), (90,0.85) & unresolved (W) \\
AdK cryst. & 214 & 1.746 & 0.000 & 0.4 & 0.99 & 0.65 & (0,0.01), (166,0.99) & unresolved (2C) \\
N.82 & 185 & 1.759 & 0.000 & 0.1 & 0.96 & 0.86 & (1,0.04), (75,0.96) & unresolved (W) \\
IL.74 & 213 & 1.775 & 0.000 & 114.1 & 0.02 & -- & (45,1.00) & multi-phase \\
AdK o/c & 214 & 1.961 & 0.002 & 3.3 & 0.18 & -- & (46,1.00) & multi-phase \\
\bottomrule
\end{tabular}

\end{table}

\textbf{Released status of all 22 pairs.} Table~\ref{tab:released} applies the released pipeline to every pair. The first attempt combines the survey seed with a fresh seed. For the eight survey passes, the fresh seed is the repeat of Table~\ref{tab:vmulti}. For the five survey multi-phase pairs, we re-ran the released two-seed check with two fresh seeds (\texttt{middle\_recheck.py}). In all five, the middle-basin rule fires in both seeds, so the multi-phase label satisfies the released rule. The nine pairs unresolved in the survey had no middle basin and failed a rule in the survey seed. They are therefore unresolved after the first attempt. Every pair that is unresolved after the first attempt receives the single retry of the released policy. The retry runs the frozen rules with two fresh seeds at the survey's $\hat\beta_c$, without re-running the estimator (\texttt{survey\_retry.py}). All survey estimates used chains of $2^{17}$ steps per grid point. In total, the one-seed survey gives 8 pass, 5 multi-phase and 9 unresolved. The released first attempt gives 5, 5 and 12. After the single retry there are 6 passes (B.44 passes on the retry), 5 multi-phase and 11 unresolved. N.74 and N.217 stay unresolved, as do all nine survey failures.

\begin{table}[H]\centering\footnotesize\setlength{\tabcolsep}{3pt}
\caption{Released pipeline on all 22 pairs (exhaustive). First attempt: survey seed and one fresh seed ($^\dagger$for the five multi-phase pairs, two fresh seeds). Retry: once, with two fresh seeds and the same estimator output. Failed rules per seed: E edge, 2D/2C two-start, W window, M middle basin. ``ok'' means that all rules pass, and ``--'' that the check was not run because the outcome was already determined. $^\ast$Survey pass on the second window pass.}\label{tab:released}
\begin{tabular}{lrrllll}
\toprule
pair & $n$ & $\hat\beta_c$ & survey label & first attempt (seed a / b) & retry (seed c / d) & released status \\
\midrule
O.16 & 154 & 1.216 & multi-phase & E,2D,W,M / E,2D,W,M$^\dagger$ & -- & multi-phase \\
N.185 & 160 & 1.345 & multi-phase & 2C,M / M$^\dagger$ & -- & multi-phase \\
N.75 & 207 & 1.393 & unresolved (W) & W / -- & W / W & unresolved \\
B.44 & 185 & 1.441 & pass & ok / W & ok / ok & pass (retry) \\
O.19 & 103 & 1.463 & pass & ok / ok & -- & pass \\
CL.64 & 71 & 1.477 & pass & ok / ok & -- & pass \\
N.74 & 50 & 1.520 & pass & ok / E & E / E & unresolved \\
N.141 & 142 & 1.521 & pass & ok / ok & -- & pass \\
N.261 & 181 & 1.526 & unresolved (W) & W / -- & W / W & unresolved \\
ID.55 & 183 & 1.570 & unresolved (2C) & 2C / -- & W / W & unresolved \\
N.271 & 235 & 1.573 & unresolved (W) & W / -- & W / W & unresolved \\
N.217 & 202 & 1.584 & pass & ok / 2C & ok / W & unresolved \\
B.38 & 210 & 1.608 & unresolved (2C) & 2C / -- & W / 2C,W & unresolved \\
N.139 & 224 & 1.618 & pass$^\ast$ & ok / ok & -- & pass \\
O.17 & 124 & 1.648 & pass & ok / ok & -- & pass \\
IL.55 & 238 & 1.651 & multi-phase & W,M / E,W,M$^\dagger$ & -- & multi-phase \\
N.288 & 239 & 1.657 & unresolved (W) & W / -- & W / ok & unresolved \\
CD.21 & 233 & 1.721 & unresolved (W) & W / -- & W / W & unresolved \\
AdK cryst. & 214 & 1.746 & unresolved (2C) & 2C / -- & 2C / 2C & unresolved \\
N.82 & 185 & 1.759 & unresolved (W) & W / -- & 2C,W / W & unresolved \\
IL.74 & 213 & 1.775 & multi-phase & 2D,W,M / 2C,W,M$^\dagger$ & -- & multi-phase \\
AdK o/c & 214 & 1.961 & multi-phase & 2D,2C,W,M / 2C,W,M$^\dagger$ & -- & multi-phase \\
\bottomrule
\end{tabular}

\end{table}

\textbf{Sensitivity to seed and temperature.} Table~\ref{tab:vmulti} repeats the checks with fresh seeds (\texttt{validity\_multi.py}). It covers the 8 pairs that passed in the survey and the synthetic reference instance. At $\hat\beta_c$ it uses the frozen rules. As an optional sensitivity analysis, it also evaluates the rules at four further temperatures, with two \emph{extensions}. The saved two-phase run of each instance supplies $\hat\wC$ and the edge occupancies, using the four-replicate reference runs where they exist.
\begin{itemize}\setlength{\itemsep}{0pt}
\item \emph{Extension 1.} Deep inside one phase, the logit form of the window rule is ill-posed. The window rule therefore also passes when both weights are below 0.01 or both are above 0.99.
\item \emph{Extension 2.} The region rules (edge and two-start) count only for regions that carry at least 1\% of the estimated mass. An asterisk marks checks where a region rule failed in a region with less than 1\% of the mass. This happened in 28 of 36 off-transition checks and does not affect the estimates.
\end{itemize}
Neither extension is part of the frozen rules. Mass gating also cannot rule out a region whose mass the estimator severely underestimates.

Three pairs need comment. For B.44, the fresh $2^{21}$ window profile gave $\mu_{\rm win}(C)=0.90$ against $\hat\wC=0.50$. The two second-pass $2^{22}$ profiles gave 0.65 and 0.83, so B.44 is unresolved under the survey protocol (\texttt{window\_recheck.json}). N.217 fails the $C$ two-start rule with $|\Delta\bar S|=32.8$ against a tolerance of 32.6. N.74 fails the edge rule in its four-replicate reference run (2.4\%), although it passed in the two-replicate survey run (0.9\%). Its estimates agree with the MH reference within 0.05 at every temperature.

References exist at $|\beta-\hat\beta_c|\ge0.03$ for N.74, CL.64, O.19 and the synthetic pair. There the single-run errors are at most 0.02. Over the 36 off-transition checks with the extensions, 2 failed outright. The estimates stayed within 0.02 of the references where these exist. This is not a validation of the whole path.

\begin{table}[H]\centering\small
\caption{Validity rules re-run with fresh seeds. At $\hat\beta_c$ we use the frozen rules. At the other four temperatures we use the rules with the two extensions (window near 0 or 1, and region rules only for regions with at least 1\% of the estimated mass). A pass away from $\hat\beta_c$ is not a validation of the whole path. E: edge. 2D/2C: $D$/$C$ two-start. W: window. M: middle basin. $^\ast$A region rule failed in a region carrying less than 1\% of the estimated mass.}\label{tab:vmulti}
\begin{tabular}{lccccc}
\toprule
instance & $\hat\beta_c-0.25$ & $-0.1$ & $\hat\beta_c$ & $+0.1$ & $+0.25$ \\
\midrule
B.44 & pass$^\ast$ & pass$^\ast$ & fail (W) & pass & pass$^\ast$ \\
CL.64 & pass$^\ast$ & pass$^\ast$ & pass & pass$^\ast$ & pass$^\ast$ \\
N.139 & pass$^\ast$ & pass$^\ast$ & pass & pass & pass$^\ast$ \\
N.141 & pass$^\ast$ & pass$^\ast$ & pass & pass$^\ast$ & pass$^\ast$ \\
N.217 & pass$^\ast$ & pass$^\ast$ & fail (2C) & pass & pass$^\ast$ \\
N.74 & pass$^\ast$ & fail (E) & fail (E) & pass$^\ast$ & pass$^\ast$ \\
O.17 & pass$^\ast$ & pass$^\ast$ & pass & pass & pass$^\ast$ \\
O.19 & pass$^\ast$ & pass$^\ast$ & pass & pass$^\ast$ & pass$^\ast$ \\
syn. & pass$^\ast$ & fail (E) & pass & pass & pass \\
\bottomrule
\end{tabular}

\end{table}

\textbf{Held-out test of the rules.} After freezing the thresholds, we generated 20 synthetic pairs with \emph{known} structure (\texttt{code/experiments/exp\_heldout\_validity.py}). They use seeds 0--9 of each type, $n=60$ and mean degree 7. \emph{Two-component} pairs consist of two disjoint correlated components of size 30, with flip noise 0.03 and 0.12. The low-noise component aligns first and creates a partially aligned phase at $k\approx30$. \emph{Single-component} controls have one component with noise 0.03. For each pair we ran one two-phase estimate with a graph-only witness and applied the frozen rules at $\hat\beta_c$. We then computed a window profile around the planted permutation at the same $\beta$. This profile uses information that the rules never see.

For two-component pairs, a transition was found in 9 of 10 cases, and all 9 were flagged. In 8 of them, the planted-reference profile has a partially aligned basin with more than 5\% of the mass (60--100\%). In the ninth, the planted-reference weight of $C$ is 0.02 against the estimate 0.5, so the flag correctly signals a wrong two-phase answer. For single-component pairs, a transition was found in 8 of 10 cases, and none was flagged. There the planted-reference weight of $C$ at $\hat\beta_c$ is 0.41--0.54. In the remaining three pairs (one two-component and two single-component), the graph-only witness missed the planted alignment, with agreement 0.00--0.23, and no transition was found. We report this as a witness failure, not as an estimate.

Table~\ref{tab:heldout} lists which rules fired. The window-profile rule fired on all 9 flagged pairs. The $D$ two-start rule fired on 2 of them, and the edge and $C$ two-start rules on 1 each. The middle-basin rule, designed after O.16, never fired. In 5 of the 9 flagged pairs, the graph-only witness was itself a partial alignment, with agreement 0.52--0.58 with the planted permutation. The optimiser had aligned only the low-noise component. The two-phase split then separates the diffuse phase from the partial phase. The window profile exposes the error, with $\mu_{\rm win}(C)\approx1$ against $\hat\wC=0.5$. The window reference shares the overlap coordinate with the estimator. The test therefore shows that the window-profile rule catches two-phase errors, including the case of a partial witness. It provides no evidence either way on the middle-basin rule.

\begin{table}[H]\centering\small
\caption{Held-out validity test. Rules that fired on each two-component pair with a detected transition ($n=60$). Agreement: fraction of positions where the graph-only witness equals the planted permutation. No rule fired on the 8 single-component pairs.}\label{tab:heldout}
\begin{tabular}{lccccccc}
\toprule
seed & agreement & $\mu_{\rm win}(C)$ & edge & $D$ two-start & $C$ two-start & window & middle basin \\
\midrule
s0 & 0.52 & 1.00 &  &  &  & $\times$ &  \\
s1 & 0.53 & 1.00 &  &  &  & $\times$ &  \\
s2 & 0.58 & 1.00 &  &  &  & $\times$ &  \\
s3 & 1.00 & 0.75 &  &  &  & $\times$ &  \\
s4 & 1.00 & 0.92 &  &  &  & $\times$ &  \\
s6 & 0.52 & 1.00 &  & $\times$ &  & $\times$ &  \\
s7 & 0.52 & 1.00 & $\times$ & $\times$ & $\times$ & $\times$ &  \\
s8 & 1.00 & 0.06 &  &  &  & $\times$ &  \\
s9 & 1.00 & 0.03 &  &  &  & $\times$ &  \\
\midrule
fired & & & 1/9 & 2/9 & 1/9 & 9/9 & 0/9 \\
\bottomrule
\end{tabular}

\end{table}

\begin{figure}[H]
\centering
\includegraphics[width=0.6\textwidth]{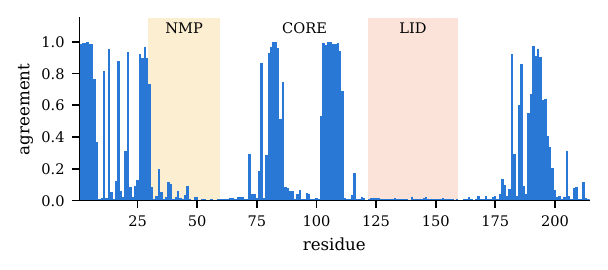}
\vspace{-5mm}
\caption{AdK open/closed ($\beta=1.96$). Per-residue agreement with the witness in the partially aligned phase. The LID and NMP domains are shaded, and 98\% of the aligned residues lie in CORE.}
\label{fig:adk}
\end{figure}

\textbf{What the partial phase aligns.} Chains restricted to the middle basin repeatedly identified the same residues, with replicate correlations above 0.996. In open and closed AdK the set comprised 45 residues, 98\% in CORE (Figure~\ref{fig:adk}). Superposing the structures on those residues gave a root-mean-square deviation (RMSD) of 0.79\,\AA\ for the set and 9.1\,\AA\ for the remaining residues. Since nearby residues often move together, we compared the aligned set to compact patches of the same size. The control median was 1.36\,\AA, with 14.5\% of patches at least as rigid as the aligned set. The corresponding fractions for O.16 and IL.74 were 1.9\% and 14.6\% (Table~\ref{tab:mid}). This comparison describes rigidity conditional on patch size and compactness. The concentration of aligned residues in CORE is consistent with its role as the LID and NMP domains close \citep{muller1996adenylate,henzlerwildman2007intrinsic}. Here the posterior uses only contacts. Coordinate-based Bayesian structural alignment can incorporate additional information \citep{green2006bayesian,rodriguez2014bayesian,wang2014bayesian}.

Contact networks have also been used to study allosteric communication \citep{delsol2006residues} and to build elastic network models \citep{tirion1996large,bahar1997direct}. Here the posterior describes a matching inferred from topology. Coordinate-based alignment methods \citep{holm1993protein,zhang2005tmalign} would be relevant comparators in a separate structural evaluation.

\textbf{Partially aligned phases.} For multi-phase pairs, a chain restricted to the middle basin gives per-residue agreement frequencies (Section~\ref{sec:q4}, Table~\ref{tab:mid}). The $C$-side two-start test compares a $C$-chain started at overlap $k_0+1$ with one started at $w$, each run for $2^{23}$ steps. It fails for AdK crystal ($\Delta S=247$), AdK open/closed, B.38, ID.55 and N.185.

\begin{table}[H]\centering\scriptsize
\caption{Partially aligned phases. Aligned: agreement frequency above 0.5 in a chain restricted to the middle basin. RMSD is computed after superposing the two conformations on the aligned residues, for the aligned residues and for the rest. The compact-patch control uses, for every centre residue, the same number of nearest residues in the first structure. It reports the median self-RMSD over patches and the fraction of patches at least as rigid as the aligned set. The random-subset control uses scattered residues and is shown for completeness.}\label{tab:mid}
\setlength{\tabcolsep}{3pt}\begin{tabular}{lrrlrrrrr}\toprule pair & $\beta$ & size & segments (residue numbers) & aligned & rest & compact patches & fraction $\le$ & random subsets \\ \midrule
AdK open/closed & 1.961 & 45 & 1--7, 26--30, 80--86, 102--111, 189--196 & 0.79 & 9.13 & 1.36 & 14.5\% & 6.98 \\
O.16 & 1.216 & 30 & 9--13, 19--24, 36--40, 42--44, 135--137 & 0.22 & 2.42 & 0.59 & 1.9\% & 1.52 \\
IL.74 & 1.775 & 42 & 4--9, 34--37, 100--106, 126--132, 160--170 & 0.45 & 1.91 & 0.65 & 14.6\% & 1.43 \\
\bottomrule\end{tabular}
\end{table}

For AdK, 97.8\% of the aligned residues lie in CORE (residues 1--29, 60--121 and 160--214). The whole CORE has a self-RMSD of 1.98\,\AA, so the aligned set is a rigid \emph{part} of CORE. Its radius of gyration (10.1\,\AA) is typical of compact patches of the same size (9.8\,\AA).

\section{Additional graph-alignment results}\label{app:alarm}

\textbf{How the reference weights were obtained.} Each of the five alignment references in Section~\ref{sec:q3} comes from a separate sampling run. On N.74 ($n=50$), plain MH crossed between the regions up to 2800 times. For CL.64 ($n=71$), O.19 ($n=103$) and the synthetic Erd\H{o}s--R\'enyi pair ($n=40$), umbrella sampling in $k$ gave 170--2400 barrier traversals. For N.141 ($n=142$), four seeds at each of five $\beta$ values supplied stratified overlap-window estimates. These last estimates share the estimator's overlap coordinate, and all five references carry Monte Carlo uncertainty.

\textbf{Comparison at the initial budget.} MH from random starts, MH from witness starts and annealed MH each receive $2^{26}$ proposals per $\beta$ ($2^{27}$ for N.74). This amounts to $2^{28.3}$--$2^{30.2}$ over the $\beta$ grid. Three whole-curve methods receive $2^{28}$ proposals each. These are PT with 24 rungs on $\hat\beta_c\pm0.3$ (a choice that favours PT), Wang--Landau in the score $S$ without a witness, and umbrella sampling in $k$ with the same witness. Every baseline therefore receives at least the estimator's budget. Table~\ref{tab:gt} gives the maximum phase-weight error and row-TV over the reference grid. PT never reaches the condensed phase of O.19 or N.141, although its swap rates are at least 0.4. High swap rates are not by themselves evidence of mixing. At $2^{28}$, Wang--Landau in $S$ is the most accurate method on CL.64 and competitive on N.74. It fails where the barrier lies along the overlap rather than the score, as for the synthetic pair, and at this budget for $n\ge103$. Umbrella sampling in $k$ traverses the barrier too rarely at $n\ge103$. The $2^{29}$ comparators of Appendix~\ref{app:details} (Table~\ref{tab:pt}) supersede these runs.

\begin{table}[H]
\caption{Maximum over the $\beta$ grid of $|\hat\wC-\wC^{\rm ref}|$ / row-TV to the reference. 2P: two-phase estimator. MH-r/MH-w: MH from random/witness starts. Ann: annealed MH. WL-$S$: Wang--Landau in $S$. Umb-$k$: umbrella sampling in $k$. For 2P we report the mean over replicates (four, or two for N.141) of one run's maximum. One run costs $2^{27.8}$--$2^{27.9}$ proposals for the whole curve. The lower rows give the reference uncertainty and the baseline budgets. On N.74, where MH mixes, all methods are within reference noise. WL-$S$ beats 2P on CL.64. WL-$S$ and Umb-$k$ fail at $n\ge103$.}\label{tab:gt}
\centering\small
\begin{tabular}{lccccc}
\toprule
 & N.74 (50) & CL.64 (71) & O.19 (103) & syn.\ ER (40) & N.141 (142) \\
\midrule
2P & 0.04/0.06 & 0.04/0.07 & 0.04/0.10 & 0.02/0.09 & 0.08/0.13 \\
MH-r & 0.04/0.04 & 0.14/0.10 & 1.00/0.91 & 0.38/0.35 & 1.00/0.86 \\
MH-w & 0.05/0.04 & 0.14/0.10 & 0.93/0.80 & 0.18/0.16 & 1.00/0.83 \\
Ann & 0.02/0.03 & 0.26/0.18 & 1.00/0.91 & 0.57/0.52 & 0.88/0.75 \\
PT & 0.03/0.03 & 0.14/0.10 & 1.00/0.91 & 0.27/0.25 & 1.00/0.86 \\
WL-$S$ & 0.03/0.02 & 0.01/0.01 & 1.00/0.99 & 0.95/0.86 & 1.00/0.82 \\
Umb-$k$ & 0.02/0.03 & 0.07/0.06 & 0.96/0.85 & 0.07/0.07 & 1.00/0.75 \\
\midrule
reference floor (TV) & 0.03 & 0.06 & 0.04 & 0.04 & 0.09 \\
reference SE of $\wC$ & -- & 0.036 & 0.007 & 0.014 & 0.037 \\
$\#\beta$ values & 9 & 7 & 7 & 7 & 5 \\
local budget/$\beta$ & $2^{27}$ & $2^{26}$ & $2^{26}$ & $2^{26}$ & $2^{26}$ \\
\bottomrule
\end{tabular}

\end{table}

\begin{figure}[H]
\centering
\includegraphics[width=0.94\textwidth]{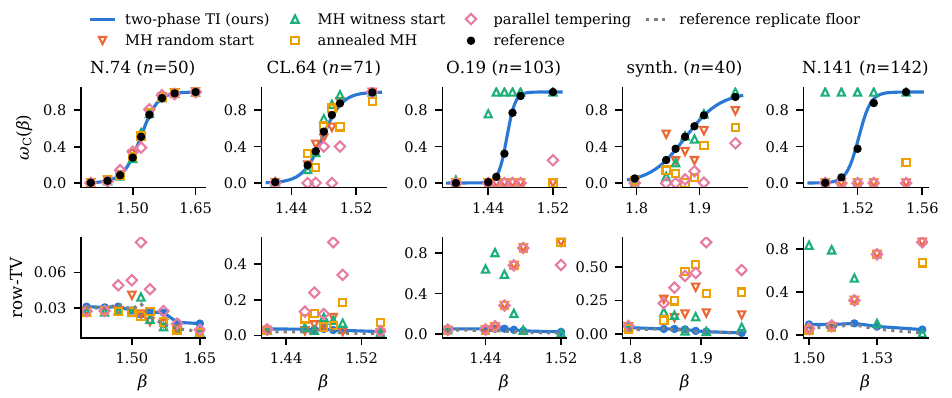}
\vspace{-2mm}
\caption{Condensed-phase weight $\wC(\beta)$ (top, as in Figure~\ref{fig:gt}) and row-TV of the marginals to the reference (bottom) on the five alignment problems with references. For the two-phase estimator we show the mean and range over replicates. The dotted line gives the reference replicate floor. In the N.141 column the upper panel marks $\beta=1.52$ and $1.56$, and the lower panel marks $1.50$ and $1.53$. The upper curve extends beyond the five evaluated temperatures; the lower panel shows errors only at the evaluated points.}
\label{fig:gtfull}
\end{figure}

\textbf{Rugged regime with exact references.} In this regime, chains started at random freeze in different diffuse states. We generated 16 synthetic correlated graphs with $n\in\{40,50\}$, mean degree 8 and flip noise $q\in\{0.03,\dots,0.12\}$. We use the model-consistent $\beta(q)=2\log\frac{1-q}{q}$. The planted $\pi^\star$ is then an exact posterior draw, and chains started at $\pi^\star$ are exactly stationary. At these $\beta$ values (4--7) the diffuse phase is rugged, and random-start chains freeze in different states. $\widehat R$, $R^\ast$ and $\Delta/\Delta_{\rm iid}$ detect all 16 wrong groups with no false alarm. Of the 64 random-start chains, 63 stay in the wrong phase and one reaches the condensed phase. We exclude that chain from both columns of Table~\ref{tab:alarm}. The false-alarm column therefore contains only the 64 planted-start chains (16 groups). The witness statements detect the wrong chains only in the 11 instances where graph-only annealing reaches the planted score. They never raise a false alarm (Table~\ref{tab:alarm}). In this regime the certificate adds direction and a guarantee, but no detection power over $\widehat R$.

\textbf{Mixing diffuse regime near the transition (silent regime).} Silent failures need a diffuse phase that mixes internally. For sparse Erd\H{o}s--R\'enyi pairs this happens at $\beta\approx1$--$1.5$. That is well below the model-consistent $\beta(q)$ at any noise level where the planted alignment is recoverable. We therefore treat $\beta$ as a tempering parameter, as for proteins. We label chains with window profiles around $\pi^\star$, using four seeds and $2^{20}$ steps per window. A chain is \emph{wrong} if the fraction of its draws with overlap at least $0.3n$ with $\pi^\star$ differs from the reference weight by more than 0.5. It is \emph{correct} if this difference is below 0.2. A group is wrong if all its labelled chains are wrong, and correct if all four chains are correct.

The 16 instances have $n\in\{40,60\}$ and seeds 0--3. They have either mean degree 7 and flip noise 0.03, or mean degree 8 and flip noise 0.08. The evaluation points are $\beta_c^{\rm ref}+\{-0.1,0.03,0.08,0.15\}$. At these points the reference weight of the planted phase is at most 0.002, 0.66--0.99, 0.99--1 and 1, respectively. Witnesses use the same graph-only annealing protocol as for proteins, with four restarts of $2^{21}$ steps. The two-phase estimate of $\beta_c$ is within 0.025 of $\beta_c^{\rm ref}$ in the 14 instances where the witness found the planted alignment.

In a first run we had used $2^{20}$ steps per restart. The witness search then failed in 8 of 16 instances, and in those instances nothing was detected and nothing was falsely flagged (\texttt{results/silent\_graph\_wT20/}). We made the re-run with $2^{21}$ steps per restart after observing these failures. It uses the default witness protocol of the protein experiments, and every instance was re-run. $\widehat R$ is the rank-normalised, folded split-$\widehat R$ \citep{vehtari2021rank}. At thresholds 1.01 and 1.05 it detects 8/55 and 3/55 wrong groups, respectively. Among the 41 all-wrong random-start groups above $\beta_c^{\rm ref}$, 39 pass at 1.01 and 40 at 1.05. None of 16 exact graph controls is flagged; among 59 occupancy-correct groups the respective counts are 5 and 0. A group costs $4\times2^{20}$ proposals and an estimator run about $2^{28}$. The per-chain ($\lambda=0$) certificate needs no extra compute. Script: \texttt{code/experiments/exp\_silent\_graph.py}. Table: \texttt{make\_silent.py}.

\begin{table}[H]\centering\small
\caption{Rugged synthetic regime. False alarms on exactly stationary (planted-start) groups or chains, and detections on random-start groups or chains in the wrong phase.}\label{tab:alarm}
\begin{tabular}{lcc}
\toprule
diagnostic & false alarms (planted starts) & detections \\
\midrule
$\widehat R\ge1.01$ (groups) & 0/16 & 16/16 \\
$R^\ast\ge1.05$ (groups) & 0/16 & 16/16 \\
$\Delta/\Delta_{\rm iid}\ge1.5$ (groups) & 0/16 & 16/16 \\
rigorous certificate ($\lambda{=}0$) (chains) & 0/64 & 39/63 \\
TI-based tilted (chains) & 0/64 & 43/63 \\
TI-based 2P occupancy error$\ge$0.5 (chains) & 0/64 & 43/63 \\
\bottomrule
\end{tabular}

\end{table}

\textbf{Standard runs on proteins.} We ran four random-start and four witness-start chains of $2^{21}$ proposals per temperature on each of the 22 protein pairs. We evaluated occupancy against the TI weights for the eight pairs that passed the one-seed survey. At $\beta=1.5$, the occupancy error reached 0.5 in 10 of 32 random-start chains and four of 32 witness-start chains. Eight of the ten and all four, respectively, belonged to groups with $\widehat R<1.01$. For N.141 at $\beta=1.5$, all four witness-started chains sit in the condensed phase ($\widehat R=1.0099$). The estimator puts the weight of this phase at 0.004, and the four-seed reference gives $0.003\pm0.0004$.

\textbf{Multi-start comparison (post hoc).} This paragraph documents the comparison in Section~\ref{sec:related}. We reanalysed the saved group occupancies of the silent-regime study above; no new chains were run. Each instance--temperature setting has four random-start and four witness-start chains, at $\beta_c^{\mathrm{ref}}+\{-0.1,0.03,0.08,0.15\}$, and we use the 56 settings from the 14 instances where the witness search found the planted alignment. The two groups' occupancies of $C$ differ by more than 0.2 in all 56 settings and by more than 0.5 in 53. In 30 of those 53, each group separately passes $\widehat R<1.01$. Which group is wrong depends on $\beta$: at $\beta_c^{\mathrm{ref}}-0.1$ the witness-started chains are wrong (median occupancy error 0.86), and above $\beta_c^{\mathrm{ref}}$ the random-started chains are wrong (median 0.90--1.00). Pooling the two groups with equal weight gives a median error in the weight of $C$ of 0.49 (maximum 0.50), against a median of $2.7\times10^{-5}$ (maximum 0.035) for the two-phase weight. Pooled $\widehat R$ could not be computed, because the chain traces were not saved. For the 22 protein pairs, using the chains of the previous paragraph at five temperatures, the two start types differ by more than 0.5 in 45 of 110 pair--temperature cells, and in only one of these do both groups pass $\widehat R<1.01$, so within-group $\widehat R$ usually flags the protein chains. The design uses the paper's witness as the optimised start, so it is only as good as the witness search, and it has no mode-reweighting step of its own. Script: \texttt{revision/scripts/e3\_existing\_evidence.py}.

\begin{figure}[H]
\centering
\includegraphics[width=\textwidth]{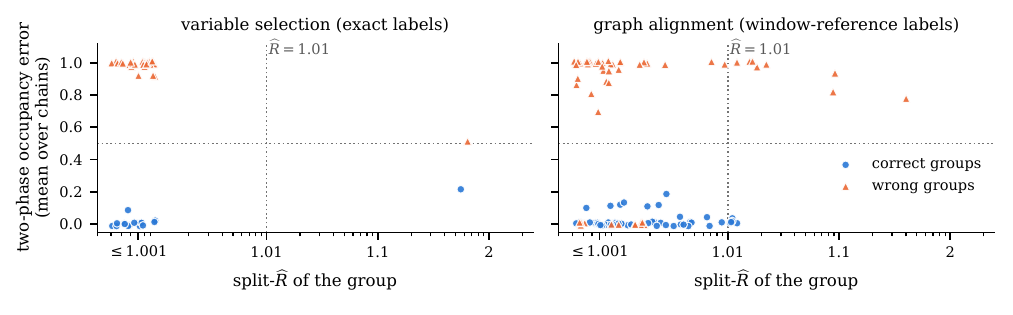}
\vspace{-3mm}
\caption{Silent regimes. Each marker is a group of four chains. It is placed by its split-$\widehat R$ (horizontal) and by the mean occupancy error $|\hat\nu(C)-\hat\wC|$ of its chains (vertical). Colour and shape give the label, which is exact for variable selection and comes from window references for graph alignment. Wrong groups mostly pass $\widehat R$ (left of the dotted line) but have occupancy errors near 1. The wrong groups with errors near 0 come from the two graph instances where the witness search failed.}
\label{fig:silent}
\end{figure}

\textbf{N.141 reference.} The reference uses stratified windows of three adjacent overlap levels, with $2^{22}$ steps per window. It uses four seeds at each $\beta\in\{1.50,1.51,1.52,1.53,1.55\}$. The means and SEs over seeds are $\wC=0.0032\pm0.0004$, $0.062\pm0.013$, $0.376\pm0.037$, $0.879\pm0.022$ and $0.9995\pm0.0001$. An independent re-implementation of the same design with different seeds agreed within the seed spread. We re-ran the N.141 baselines at $2^{26}$ proposals per $\beta$ for the local methods and $2^{28}$ for the whole-curve methods. The earlier runs, at lower budgets, are kept in \texttt{results/r3/}.

\section{Experimental details}\label{app:details}

\begin{algorithm}[H]
\caption{Witness-anchored two-phase estimator}\label{alg:two}
\begin{algorithmic}[1]
\small
\REQUIRE Supported witness $w$, regions $C,D$, temperature grids and sampling budgets
\STATE Use $(t,g)=(\lambda,\ell)$ for variable selection and $(t,g)=(\beta,S)$ for permutations.
\STATE Starting from $F_D(0)=\log\rho(D)$, integrate the sampled $D$-restricted means of $g$ upwards by the trapezoid rule.
\STATE For variable selection, integrate upwards on $C$ from $\log\rho(C)$.
\STATE For permutations, estimate the nested anchor at $\beta_{\rm hi}$ and integrate downwards: $\hat F_C(\beta)=\hat F_C(\beta_{\rm hi})-\int_{\beta}^{\beta_{\rm hi}}\hat f_C(u)\,du$, with $\hat f_C$ the sampled mean score.
\STATE For permutation witness refinement, restart with a higher-scoring configuration if found, subject to the run's prescribed restart budget.
\STATE Compute weights, evidence and marginals from \eqref{eq:mix}. Report the sampled Riemann bracket as a diagnostic.
\STATE On the common grid range, find the first crossing of $\hat F_C-\hat F_D$. With no crossing, record an abstention and omit the transition screen.
\STATE When a crossing exists, screen at $\hat\beta_c$ on two seeds. Retry an unresolved outcome once on the same estimate with two fresh seeds.
\ENSURE Regional estimates and occupancy diagnostics; for alignment, crossing and screening status. Only passing alignment estimates are released.
\end{algorithmic}
\end{algorithm}

\textbf{Samplers.}
\begin{itemize}\setlength{\itemsep}{0pt}
\item Random-transposition Metropolis, with $O(n)$ score differences.
\item Restricted chains reject moves that leave the region.
\item PT uses adjacent swaps after each sweep. The tuned ladder has 24 rungs, concentrated on $[\beta_c-0.3,\beta_c+0.3]$, and includes the evaluation $\beta$ values.
\item Wang--Landau in $S$ uses the range $[S_{\rm lo},S(w)]$, where $S_{\rm lo}$ is five standard deviations below the diffuse mean at the lowest evaluation $\beta$. The stage length is $2^{21}$ at the $2^{28}$ budget, and the flatness criterion is 0.5. The modification factor $f$ is halved when the histogram is flat. Production runs use fixed weights on visited bins and are reweighted to each $\beta$.
\item Umbrella sampling in $k$ builds a Wang--Landau bias up to the condensed-phase mode and applies two flat-histogram refinements. It then runs a fixed-bias production and reweights exactly.
\end{itemize}

\textbf{Two-phase runs.}
\begin{itemize}\setlength{\itemsep}{0pt}
\item Grids: $\beta\in[0,2.6]$ for $D$ and $[1,6]$ for $C$, with step 0.02.
\item Chain length: $2^{18}$ per grid point for the reference comparisons and $2^{17}$ for the 22-pair survey, with four times as many on $[1,2.5]$. The first quarter is discarded, and chains are warm-started along the path.
\item At each nested level $a$, a $2^{20}$-step pilot selects the largest integer $b\in[a+1,n-2]$ for which at least 10\% of retained draws satisfy $k\ge b$. If none qualifies, take $b=a+1$. An independent $2^{22}$-step chain at the same restriction estimates the fraction entering the next level. Stop at $n-2$. The implementation floors an estimated fraction at one divided by the number of retained draws. Earlier saved records contain the fractions but omit the flag for this safeguard.
\item Witness refinement: if any chain finds $S>S(w)$, the witness is replaced and the run restarted. This happened once (AdK open/closed, $429\to505$).
\end{itemize}

\textbf{Variable selection: model.} Let $y\in\mathbb R^N$ be a centred response and $X\in\mathbb R^{N\times p}$ standardised predictors. Model $\gamma$ is $y=\alpha\mathbf 1+X_\gamma b_\gamma+\varepsilon$ with $\varepsilon\sim N(0,\sigma^2I)$. It has a flat prior on $\alpha$, Jeffreys' prior on $\sigma^2$ and Zellner's $g$-prior $b_\gamma\sim N(0,g\sigma^2(X_\gamma^\top X_\gamma)^{-1})$ with $g=N$. Throughout, the likelihood is the Bayes factor against the null model \citep{liang2008mixtures},
\[
L(\gamma)=(1+g)^{(N-1-|\gamma|)/2}\,\{1+g(1-R^2_\gamma)\}^{-(N-1)/2}.
\]
Here $R^2_\gamma$ is the coefficient of determination of $X_\gamma$. We compute it by Cholesky factorisation of $X_\gamma^\top X_\gamma$ and cap it at $1-10^{-12}$. The prior is $\rho(\gamma)=\prod_jh^{\gamma_j}(1-h)^{1-\gamma_j}$. Hence $Z=\sum_\gamma\rho L$ is the evidence \emph{relative to the null model}. Constants from $\alpha$, $\sigma^2$ and $y^\top y$ are common to all models and omitted. They do not affect any reported log-evidence error.

At $p=200$, all samplers, FP-TI, the two-phase estimator and the floor use the same truncated prior. This is the Bernoulli$(h)$ product measure restricted to $\{|\gamma|\le c\}$ with cap $c=60$, left unnormalised. Then $\Lambda(0)=\log\Pr[\mathrm{Bin}(p,h)\le c]$ and $\rho(D)=\rho(\mathcal X)-\rho(C)$. For $C=\{\gamma\supseteq w\}$ with $r=|w|$, $\rho(C)=h^{r}\Pr[\mathrm{Bin}(p-r,h)\le c-r]$. The floor uses $\rho(w)=h^r(1-h)^{p-r}$, which the cap does not change. For the normalised truncated prior, divide every mass by $\Pr[\mathrm{Bin}(p,h)\le c]$. All log-evidence differences are unchanged. The code of the reported runs used the untruncated anchors $\Lambda(0)=0$ and $F_C(0)=r\log h$. For our designs ($r\in\{18,19\}$) the binomial tails are at most $2.4\times10^{-53}$ and $7.6\times10^{-32}$. These are below the double-precision resolution of the reported values, so no reported number changes (\texttt{results/truncation\_anchor\_check.json}). The code now uses the exact expressions. At $p=20$ we enumerate all $2^{20}$ models. Because $N>p$ and the predictors are continuous, every Gram submatrix is non-singular with probability one, and none was singular.

\textbf{Variable selection: generators} (\texttt{gacert2/bvs.py}). Entries of $X$ start as i.i.d.\ $N(0,1)$, and the noise is $\varepsilon\sim N(0,1)$. After generation, the columns of $X$ are standardised and $y$ is centred.
\begin{itemize}\setlength{\itemsep}{0pt}
\item \emph{Suppressor.} Each block has six columns, with $x_6=-\sum_{i<6}x_i+\eta u$, $\eta=0.3$ and $u\sim N(0,1)$. The response is $y=a\sum_bu_b+\varepsilon$, and the columns are randomly permuted. At $p=20$ we use $N=200$, 1 block, $h=0.05$, and $a=1.0$ (strong) or $0.12$ (weak). At $p=200$ we use $N=300$, 3 blocks, $a=1.0$ and $h=0.02$. The silent-regime instances use $a\in\{0.6,0.8,1.0\}$.
\item \emph{Decoy.} Each block has 6 true columns $T_b$ and a decoy $d_b=s_b/\mathrm{sd}(s_b)+0.4z$, with $s_b=\sum_{i\in T_b}x_i$ and $z\sim N(0,1)$. The response is $y=0.7\sum_bs_b+\varepsilon$. At $p=20$ we use $N=300$, 1 block and $h=0.05$. At $p=200$ we use $N=400$, 3 blocks and $h=0.02$.
\item \emph{Witness.} We compare forward selection, lasso followed by backward elimination, backward elimination from the full model when available, and the best state visited by the 12 non-oracle chains. We take the candidate with the largest log posterior. A search supplied the selected witness in all 27 saved instances, including three weak-signal controls. In the decoy design the true block is the posterior mode. Yet local MCMC started empty, from the prior or at the greedy solution often locks onto the decoy.
\item \emph{Runs.} Seeds are 0--5 (1--6 for the suppressor design at $p=200$). There are 4 chains per start, each of $2^{20}$ steps. Moves add, delete or swap a predictor, with toggling and swapping equally likely. FP-TI uses the 41-point schedule $\lambda_i=(i/40)^4$, with $2^{16}$ steps per point and 2 replicates averaged. Two-phase TI uses $C=\{\gamma\supseteq w\}$, integrates both regions upward from their exact prior anchors, and has 2 replicates.
\end{itemize}

\textbf{Graph alignment: normaliser.} With counting measure and a free $\beta$, $\Lambda(\beta)=\log\sum_\pi e^{\beta S(\pi)}$ is a partition function. By the edge-channel lemma (Appendix~\ref{app:proofs}), $\Lambda(\beta)-\log n!+c(A,B;p)$ is the log evidence $\log p(B\mid A)$ of \emph{every} edge channel $p$ whose log-odds equal $\beta$. A certified deficit of a TI estimate of $\Lambda(\beta)$ is therefore a certified deficit of each of these log evidences. For proteins, we do not claim that any such channel generated the data, and $\beta$ is a free inverse temperature. Phase weights and marginals do not depend on this distinction.

\textbf{Compute.} All runs used a 2-core x86-64 virtual machine with Python 3.11 and Numba. One two-phase run takes 12--70\,s ($n=50$--$239$) and $2^{27}$--$2^{28}$ proposals. The experiments of Appendices~\ref{app:r15cert} and \ref{app:r15p1} took 37.2 CPU-hours ($2^{37.84}$ proposals, Table~\ref{tab:ledger}). Development smoke tests and post-hoc checks added about 0.5 CPU-hours. All other experiments took about 10 CPU-hours.

\textbf{Sensitivity.} We varied $k_0\in\{0.2,0.3,0.5\}n$ and $\beta_{\rm hi}\in\{6,8\}$, with independent seeds and 2 runs each. The resulting $\hat\beta_c$ values are as follows.
\begin{itemize}\setlength{\itemsep}{0pt}
\item O.19: 1.4630--1.4647 (reference 1.4638).
\item CL.64: 1.4728--1.4787 (reference 1.4770).
\item N.74: 1.5162--1.5178, but 1.5245 at $k_0=0.5n$ (reference 1.5193). There $C$ cuts into this small protein's broad condensed phase.
\end{itemize}

\textbf{End-to-end replication and error budget.} For each reference instance we re-ran the entire pipeline three times, or five times for O.19 and N.141 (\texttt{code/experiments/pipeline\_rep.py}). Every stage received fresh seeds. These stages are the graph-only witness search with four annealing restarts, restricted TI with witness refinement, and the nested reference. The default search anneals for $T=2^{21}$ proposals per restart at $n\le110$ and $T=2^{23}$ above 110, then takes $T/8$ more steps at $\beta=5$. Historical budgets for individual cached witnesses were not recorded. The estimator budget includes a $2^{24}$-step reference run whose best state can refine the witness. The nested reference supplies the final anchor fraction. Table~\ref{tab:budget} separates the error sources at $\beta^\ast$, the reference grid point nearest $\beta_c$.
\begin{itemize}\setlength{\itemsep}{0pt}
\item The Monte Carlo SE of each TI path comes from per-grid-point batch means. These are combined with trapezoid weights, treating grid points as independent.
\item The anchor SE is that of the estimated $\log\mu_{\beta_{\rm hi}}(W\mid C)$. The transposition-ball sum itself is exact.
\item The Riemann half-width is computed from the \emph{estimated} restricted means. It is a guaranteed discretisation bracket only when the means are exact (Proposition~\ref{prop:cons}(ii)), so here it is a numerical diagnostic. Its logit half-width at $\hat\beta_c$ is 0.5--2.0 on the reference instances. This is far above the end-to-end spread, because the trapezoid rule is much more accurate than a one-sided sum.
\end{itemize}
The errors propagate to $\operatorname{logit}\hat\wC=\hat F_C-\hat F_D$ directly. They propagate to $\log Z=\log(e^{F_C}+e^{F_D})$ with weights $(\hat\wC,1-\hat\wC)$. They propagate to $\hat\beta_c$ through division by the latent heat $|\E_{C}S-\E_{D}S|$ at $\hat\beta_c$. At $n\ge71$, the end-to-end standard deviation is 1.5--1.9 times the within-run SEs combined in quadrature. In logit units it is 0.19 against 0.13 on CL.64 over three runs, 0.27 against 0.14 on O.19, and 0.32 against 0.20 on N.141 over five runs. The within-run SEs treat warm-started neighbouring grid points as independent. They also omit variation from the witness search and restarts. We therefore use the spread over independent full-pipeline replicates as the primary uncertainty.

Replicate spread says nothing about a discretisation bias shared by all replicates. We measured that separately by halving the mesh (Table~\ref{tab:mesh}, \texttt{mesh\_half.py}). For O.19 and N.141 we halved the $\beta$ step from 0.02 to 0.01 on both branches. For the $p=200$ variable-selection instance we refined the $\lambda$ schedule from 41 to 81 points. For the graphs, the standard-mesh values are the five full-pipeline replicates, each of which re-ran the witness search. Every run returned a witness with the best known score, although the permutation may differ. The three halved-mesh runs reuse the cached witness, with fresh TI and nested references. The graph comparison is therefore between independent pipelines rather than a controlled comparison of grids, with witness variation limited to witnesses of equal score. For variable selection, both schedules use the same data-only witness and four fresh TI runs each, so this comparison is controlled.

Halving the mesh changes $\hat\beta_c$ by at most 0.0005, logit $\hat\wC(\beta^\ast)$ by about 0.1 and $\log\hat Z$ by at most 0.08 nats. Each change is within about one standard error of the difference and inside the replicate spread. So halving the mesh produces no change that is detectable above the Monte Carlo variation. This is sensitivity evidence at the resolution of the experiment. It is neither an isolated estimate of the discretisation bias nor a bound on it.

\begin{table}[H]\centering\small
\caption{Mesh halving. Mean$\pm$sd (number of independent runs) with the standard and the halved TI mesh, and the difference of means$\pm$its SE. For the graphs, the standard mesh uses the full-pipeline replicates (witness re-searched) and the halved mesh uses the cached witness, so the runs come from independent pipelines. For variable selection, both use the same witness, so the comparison is controlled. Graphs are evaluated at $\beta^\ast$, the reference grid point nearest $\beta_c$, where $\log\hat Z$ is the log partition function. Variable selection is evaluated at $\lambda=1$.}\label{tab:mesh}
\begin{tabular}{llccc}
\toprule
instance & quantity & standard mesh & halved mesh & difference \\
\midrule
O.19 & $\hat\beta_c$ & $1.4627\pm0.0014$ (5) & $1.4632\pm0.0005$ (3) & $+0.0005\pm0.0007$ \\
O.19 & logit $\hat\wC(\beta^\ast)$ & $-0.532\pm0.268$ (5) & $-0.624\pm0.094$ (3) & $-0.092\pm0.132$ \\
O.19 & $\log\hat Z$ & $425.151\pm0.080$ (5) & $425.130\pm0.037$ (3) & $-0.021\pm0.041$ \\
N.141 & $\hat\beta_c$ & $1.5201\pm0.0012$ (5) & $1.5205\pm0.0008$ (3) & $+0.0004\pm0.0007$ \\
N.141 & logit $\hat\wC(\beta^\ast)$ & $-0.039\pm0.318$ (5) & $-0.141\pm0.204$ (3) & $-0.101\pm0.185$ \\
N.141 & $\log\hat Z$ & $621.172\pm0.172$ (5) & $621.097\pm0.095$ (3) & $-0.075\pm0.095$ \\
VS, $p{=}200$ & $\log\hat Z$ & $109.859\pm0.063$ (4) & $109.887\pm0.016$ (4) & $+0.028\pm0.033$ \\
\bottomrule
\end{tabular}

\end{table}

\begin{table}[H]\centering\small
\caption{End-to-end replicates (all stages re-seeded) and error budget at $\beta^\ast$. MC and anchor SEs are within-run and treat grid points as independent. The end-to-end sd over runs is the primary uncertainty. $^\ast$Riemann half-widths use estimated means and are diagnostics, not bounds.}\label{tab:budget}
\resizebox{\linewidth}{!}{\begin{tabular}{lccccc}
\toprule
 & N.74 (50) & CL.64 (71) & O.19 (103) & syn. (40) & N.141 (142) \\
\midrule
$\hat\beta_c$ (mean$\pm$sd over runs) & 1.5184$\pm$0.0012 & 1.4772$\pm$0.0023 & 1.4627$\pm$0.0014 & 1.8769$\pm$0.0005 & 1.5201$\pm$0.0012 \\
independent full-pipeline runs & 3 & 3 & 5 & 3 & 5 \\
$\beta_c$ reference & 1.5193 & 1.4770 & 1.4638 & 1.8760 & 1.5220 \\
max $|\hat\wC-\wC^{\rm ref}|$ (range) & 0.01--0.02 & 0.01--0.05 & 0.01--0.10 & 0.01--0.01 & 0.02--0.19 \\
\midrule
logit $\hat\wC$ at $\beta^\ast$: MC SE & 0.08 & 0.12 & 0.11 & 0.03 & 0.18 \\
\quad anchor SE ($\mu(W|C)$) & 0.00 & 0.04 & 0.08 & 0.00 & 0.10 \\
\quad Riemann half-width$^\ast$ & 0.75 & 1.17 & 1.14 & 0.48 & 1.99 \\
\quad end-to-end sd & 0.06 & 0.19 & 0.27 & 0.02 & 0.32 \\
$\log Z(\beta^\ast)$: SE / half-width$^\ast$ / sd & 0.04 / 0.38 / 0.03 & 0.07 / 0.62 / 0.11 & 0.05 / 0.53 / 0.08 & 0.01 / 0.24 / 0.02 & 0.10 / 0.99 / 0.17 \\
$\beta_c$: SE / half-width$^\ast$ & 0.0015 / 0.0150 & 0.0015 / 0.0140 & 0.0007 / 0.0059 & 0.0008 / 0.0134 & 0.0008 / 0.0075 \\
\bottomrule
\end{tabular}
}
\end{table}

\textbf{Per-run status.} Table~\ref{tab:runs} lists every full-pipeline replicate, and none is omitted from any accuracy summary. For each run it gives the witness found (``best'' means the best known score) and the number of estimator restarts after witness refinement. It also gives $\hat\beta_c$ and the maximum phase-weight error against the reference. The status columns give the released diagnostic, that is, the frozen rules at the run's own $\hat\beta_c$ with two seeds (\texttt{replicate\_status.py}). Where the first attempt was unresolved, they also give the bounded retry (\texttt{retry\_status.py}). The last columns give the cost of the run and of its checks.

One limitation applies. The replicate files do not store the TI chains, so every check uses dedicated restricted chains started afresh at $\hat\beta_c$. This includes the edge occupancy, which uses $2^{20}$ steps. The checks therefore screen the estimator output, namely its $\hat\beta_c$ and the witness. They do not directly establish that the particular TI trajectories used for integration mixed. We keep three quantities separate, namely estimate accuracy (the error column), diagnostic acceptance (status) and cost. Every run found a witness with the best known score. Two synthetic runs needed one estimator restart after witness refinement.

\emph{Bounded policy.} After an unresolved first attempt, the released policy allows exactly one retry, with two fresh seeds, on the same estimator output. The additional cost comes from the fresh checks. If both retry seeds flag a middle basin, the final label is \emph{multi-phase}. Any other unsuccessful retry is \emph{unresolved}. Both outcomes withhold the estimate. On the first attempt, 14 of 19 runs pass. All three N.74 runs are unresolved because of the edge rule, with errors 0.01--0.03, and they stay unresolved after the retry. At this budget the released pipeline thus returns no passing N.74 output, although its estimates are accurate. The two unresolved N.141 runs failed the window rule in one seed, with errors 0.12 and 0.07, and they pass on the retry. This shows why the retry is bounded and recorded, since it can accept a favourable fluctuation without improving the estimate. The two least accurate runs (N.141, 0.19) pass on the first attempt, so a pass is a screen, not an accuracy guarantee.

\emph{Cost of a passing output under this policy.} A passing output costs $2^{28.6}$--$2^{29.3}$ proposals when the first attempt passes (14 runs). It costs $2^{29.9}$ for the two N.141 runs that pass on the retry. The three N.74 runs spend $2^{29.1}$ each and return \emph{unresolved}. The first-attempt two-seed check alone costs $2^{27.1}$--$2^{28.4}$ proposals.

\begin{table}[tbp]\centering\scriptsize
\caption{Every full-pipeline replicate under the released policy. We show the first two-seed attempt and, if it was unresolved, the single retry (two fresh seeds, same output). Failed rules per seed: E edge, 2D/2C two-start, W window, M middle basin. Checks use dedicated restricted chains, not the saved TI trajectories. Proposals and seconds cover the pipeline and the first two-seed check, plus the retry where there is one. $^\ddagger$Wall-clock times are for single processes on the 2-core machine, never on an otherwise idle core. Pipeline and first-attempt times were measured with at least one other job running, which inflates the two-seed check times. Retry times were measured with exactly two jobs on two cores. They are not comparable with the one-seed timings of Table~\ref{tab:pt}.}\label{tab:runs}
\resizebox{\linewidth}{!}{\begin{tabular}{llcccccccc}
\toprule
inst. & run & witness & restarts & $\hat\beta_c$ & max $|\Delta\wC|$ & first attempt (seed 1 / 2) & retry (seed 3 / 4) & proposals & seconds$^\ddagger$ \\
\midrule
N.74 & 1 & best & 0 & 1.5183 & 0.012 & unresolved (ok / E) & unresolved (E / ok) & $2^{27.9}$ + $2^{27.3}$ + $2^{27.3}$ & 32 + 41 + 14 \\
N.74 & 2 & best & 0 & 1.5197 & 0.012 & unresolved (ok / E) & unresolved (E / E) & $2^{27.9}$ + $2^{27.3}$ + $2^{27.3}$ & 31 + 41 + 14 \\
N.74 & 3 & best & 0 & 1.5173 & 0.025 & unresolved (E / E) & unresolved (E / E) & $2^{27.9}$ + $2^{27.3}$ + $2^{27.3}$ & 34 + 41 + 15 \\
CL.64 & 1 & best & 0 & 1.4747 & 0.055 & pass (ok / ok) & -- & $2^{27.9}$ + $2^{27.6}$ & 43 + 80 \\
CL.64 & 2 & best & 0 & 1.4775 & 0.014 & pass (ok / ok) & -- & $2^{27.9}$ + $2^{27.6}$ & 43 + 73 \\
CL.64 & 3 & best & 0 & 1.4793 & 0.051 & pass (ok / ok) & -- & $2^{27.9}$ + $2^{27.6}$ & 45 + 75 \\
O.19 & 1 & best & 0 & 1.4617 & 0.093 & pass (ok / ok) & -- & $2^{28.0}$ + $2^{28.0}$ & 47 + 118 \\
O.19 & 2 & best & 0 & 1.4644 & 0.024 & pass (ok / ok) & -- & $2^{28.0}$ + $2^{28.0}$ & 51 + 118 \\
O.19 & 3 & best & 0 & 1.4615 & 0.103 & pass (ok / ok) & -- & $2^{28.0}$ + $2^{28.0}$ & 48 + 119 \\
O.19 & 4 & best & 0 & 1.4641 & 0.014 & pass (ok / ok) & -- & $2^{28.0}$ + $2^{28.0}$ & 44 + 119 \\
O.19 & 5 & best & 0 & 1.4619 & 0.085 & pass (ok / ok) & -- & $2^{28.0}$ + $2^{28.0}$ & 45 + 121 \\
syn. & 1 & best & 1 & 1.8765 & 0.011 & pass (ok / ok) & -- & $2^{28.9}$ + $2^{27.1}$ & 63 + 39 \\
syn. & 2 & best & 0 & 1.8768 & 0.009 & pass (ok / ok) & -- & $2^{28.0}$ + $2^{27.1}$ & 31 + 38 \\
syn. & 3 & best & 1 & 1.8775 & 0.013 & pass (ok / ok) & -- & $2^{28.9}$ + $2^{27.1}$ & 62 + 39 \\
N.141 & 1 & best & 0 & 1.5191 & 0.186 & pass (ok / ok) & -- & $2^{28.1}$ + $2^{28.4}$ & 70 + 206 \\
N.141 & 2 & best & 0 & 1.5190 & 0.188 & pass (ok / ok) & -- & $2^{28.1}$ + $2^{28.4}$ & 71 + 205 \\
N.141 & 3 & best & 0 & 1.5218 & 0.024 & pass (ok / ok) & -- & $2^{28.1}$ + $2^{28.4}$ & 68 + 203 \\
N.141 & 4 & best & 0 & 1.5200 & 0.121 & unresolved (ok / W) & pass (ok / ok) & $2^{28.1}$ + $2^{28.4}$ + $2^{28.4}$ & 69 + 204 + 60 \\
N.141 & 5 & best & 0 & 1.5208 & 0.072 & unresolved (ok / W) & pass (ok / ok) & $2^{28.1}$ + $2^{28.4}$ + $2^{28.4}$ & 69 + 206 + 59 \\
\bottomrule
\end{tabular}
}
\end{table}

\textbf{Full cost accounting.} Table~\ref{tab:cost} counts every proposal of one run with its diagnostic, using one seed of the frozen rules at $\hat\beta_c$. It averages over all full-pipeline replicates (five for O.19 and N.141, three otherwise). The released two-seed diagnostic adds one more seed of the checks. The count includes the witness search, the estimator runs (with restarts after witness refinement), the nested reference and the screen. The screen's checks are the window profile at $2^{21}$ steps per window, the $D$ two-start test ($2\times2^{22}$) and the $C$ two-start test ($2\times2^{23}$).

\begin{table}[H]\centering\small
\caption{Proposals (not time) per run of the pipeline with diagnostic checks, using \emph{one diagnostic seed} of the frozen rules. Means are over all full-pipeline replicates (five for O.19 and N.141, three otherwise). The released pipeline uses two seeds and at most one two-seed retry, and its per-run proposals are in Table~\ref{tab:runs}.}\label{tab:cost}
\begin{tabular}{lccccc}
\toprule
 & N.74 & CL.64 & O.19 & syn. & N.141 \\
\midrule
witness search (4 restarts) & $2^{23.2}$ & $2^{23.2}$ & $2^{23.2}$ & $2^{23.2}$ & $2^{25.2}$ \\
estimator (incl.\ refinement restarts) & $2^{27.9}$ & $2^{27.8}$ & $2^{27.8}$ & $2^{28.6}$ & $2^{27.9}$ \\
nested reference & $2^{22.3}$ & $2^{22.3}$ & $2^{23.3}$ & $2^{22.3}$ & $2^{23.0}$ \\
validity checks & $2^{26.3}$ & $2^{26.6}$ & $2^{27.0}$ & $2^{26.1}$ & $2^{27.4}$ \\
pipeline with diagnostic checks (one seed) & $2^{28.3}$ & $2^{28.4}$ & $2^{28.6}$ & $2^{28.9}$ & $2^{28.8}$ \\
\bottomrule
\end{tabular}

\end{table}

\textbf{Comparators at an approximately matched per-run budget.} Every comparator run in Table~\ref{tab:pt} receives $2^{29}$ proposals. The one-seed pipeline costs $2^{28.3}$--$2^{28.9}$ per run (Table~\ref{tab:cost}), which is at most $2^{29}$ on every instance. The released pipeline's first two-seed attempt costs $2^{28.6}$--$2^{29.3}$ (Table~\ref{tab:runs}). Its budget is therefore only approximately matched. It is up to $2^{0.3}\approx1.23$ times the comparators' budget on the synthetic pair and N.141, and $2^{29.9}$ (about 1.87 times) for the two N.141 runs that needed the retry. The three strongest comparators were run with three independent seeds. These are witness-seeded PT, extended-range Wang--Landau and direct windows. Broad-ladder PT was run with one seed.
\begin{itemize}\setlength{\itemsep}{0pt}
\item PT uses a geometric ladder of 32 rungs plus the evaluation values. The ladder runs from $\beta=0.5$, where random-transposition MH mixes freely, to $\max\beta+0.5$. Every replica is initialised either at random or at the witness.
\item Extended-range Wang--Landau is Wang--Landau in $S$ with the score range extended to the trivial maximum $\min(|E_A|,|E_B|)$, the smaller of the two edge counts. States above $S(w)$ are therefore not excluded.
\item Direct stratified-window estimation runs at each evaluation $\beta$, with the budget split evenly.
\end{itemize}
For N.141 the reference is itself a window estimate with more budget, so the direct-window row there is not an independent comparison.

\begin{table}[H]\centering\small
\caption{Approximately matched per-run budget. Each comparator receives $2^{29}$ proposals per run. The pipeline costs $2^{28.3}$--$2^{28.9}$ per run with one diagnostic seed, and $2^{28.6}$--$2^{29.3}$ with the released two-seed first attempt. This is up to 23\% above $2^{29}$ on the synthetic pair and N.141, and $2^{29.9}$ after a retry. Repeating runs over independent seeds is additional compute, used only to measure variability. Upper block: median [min, max] over independent runs (their number in parentheses) of the maximum over the reference grid of $|\hat\wC-\wC^{\rm ref}|$. For 2P these are all full-pipeline replicates, none omitted (Table~\ref{tab:runs}). The references are Monte Carlo estimates, not exact values. Lower block: mean wall-clock seconds per run of a single process over the same runs. For 2P this is the \emph{one-seed protocol}, namely the full pipeline plus one seed of the screen at $\hat\beta_c$, with edge occupancy from the estimator's chains. Timings were taken on the 2-core machine, usually with another job running on the second core. They are descriptive and not comparable with the two-seed times of Table~\ref{tab:runs}, and they imply no speed ranking of the released two-seed procedure.}\label{tab:pt}
\resizebox{\linewidth}{!}{\begin{tabular}{lccccc}
\toprule
 & N.74 & CL.64 & O.19 & syn. & N.141 \\
\midrule
\multicolumn{6}{l}{max $|\hat\wC-\wC^{\rm ref}|$: median [min, max] over independent runs} \\
2P, full pipeline & 0.01 [0.01,0.02] (3) & 0.05 [0.01,0.05] (3) & 0.09 [0.01,0.10] (5) & 0.01 [0.01,0.01] (3) & 0.12 [0.02,0.19] (5) \\
PT, broad ladder & 0.05 (1) & 0.07 (1) & 0.99 (1) & 0.62 (1) & 0.95 (1) \\
PT, broad, witness-seeded & 0.03 [0.01,0.04] (3) & 0.05 [0.04,0.26] (3) & 0.97 [0.88,0.99] (3) & 0.03 [0.03,0.12] (3) & 1.00 [1.00,1.00] (3) \\
WL-$S$, range to $\min(|E_A|,|E_B|)$ & 0.01 [0.01,0.02] (3) & 0.02 [0.01,0.08] (3) & 0.03 [0.01,0.05] (3) & 0.95 [0.95,0.95] (3) & 1.00 [0.20,1.00] (3) \\
direct windows & 0.03 [0.02,0.04] (3) & 0.06 [0.05,0.08] (3) & 0.15 [0.15,0.32] (3) & 0.04 [0.03,0.06] (3) & 0.14 [0.08,0.31] (3) \\
\midrule
\multicolumn{6}{l}{wall-clock seconds per run, one process; 2P with one diagnostic seed; other core busy} \\
2P: pipeline + one-seed checks & 32 + 7 & 44 + 13 & 47 + 17 & 52 + 7 & 70 + 30 \\
PT, broad & 98 & 115 & 132 & 89 & 187 \\
PT, witness-seeded & 84 & 110 & 122 & 86 & 165 \\
WL-$S$ ext. & 64 & 97 & 96 & 67 & 126 \\
direct windows & 45 & 68 & 66 & 50 & 93 \\
\bottomrule
\end{tabular}
}
\end{table}

\textbf{Practical use.} Our results suggest a simple protocol for discrete posteriors with a suspected phase transition.
\begin{enumerate}\setlength{\itemsep}{0pt}
\item Find a witness by optimisation and compare any TI evidence estimate with the witness floor. A floor above the estimate is a certified error.
\item Run the two-phase estimator along the tempering or power-posterior path. One run costs about as much as local MH at four values of $\beta$. It returns the weights, the marginals and the evidence along the whole path.
\item Apply the screen at $\hat\beta_c$ with two seeds. If it is unresolved, retry it at most once with two fresh seeds. Withhold the estimate after an unsuccessful retry. Report \emph{multi-phase} when both retry seeds flag a middle basin, and \emph{unresolved} otherwise. A pass yields a screened estimate, not a validated one. On held-out synthetic pairs, a third of the returned estimates still had errors above 0.05 (Appendix~\ref{app:r15p1}).
\item Use the occupancy errors to decide which existing chains to trust, with replicate chains for statements about the sampling law.
\end{enumerate}
When the optimiser misses the condensed basin, none of these steps fires. The witness search therefore deserves a budget comparable to that of the sampler.

\section{Certifying standard and parallel-tempering TI on proteins}\label{app:r15cert}

This appendix gives the protocols and full results for the protein certification in Section~\ref{sec:q1}. All floors are guaranteed bounds, deterministic and with no Monte Carlo in the bound. Quantities labelled TI-based come from the released two-phase runs and are used only for placement and context. The scripts are \texttt{r15\_fpti\_cert.py}, \texttt{r15\_m1\_analyze.py}, \texttt{r15\_mass\_floor.py}, \texttt{r15\_pt\_ti.py} and \texttt{r15\_delay\_check.py}. Every result file records its configuration, seeds, proposals, wall-clock time and the SHA-256 of the code that produced it.

\textbf{Standard TI: protocol.} We run unrestricted random-transposition MH, started from a seeded uniform random permutation. It is warm-started along $\beta\in\{0,0.02,\dots,3\}$, with $T$ proposals per point and $4T$ on $[1,2.5]$, as in the estimator's schedule. The anchor is $\log n!$, and integration uses the trapezoid rule. We use three budgets.
\begin{itemize}\setlength{\itemsep}{0pt}
\item $T=2^{21}$, that is, $2^{29.6}$ per run, with seeds 101 and 102. This is the primary budget.
\item $T=2^{19}$, that is, $2^{27.6}$ per run, with seed 101.
\item $T=2^{17}$, that is, $2^{25.6}$ per run, with seeds 101 and 102.
\end{itemize}
The $2^{21}$ runs ran first, smallest $n$ first. The point floor is $\beta S^\ast$, where $S^\ast$ is the larger of the cached graph-only witness score and the best score the run found. In all 110 protein runs, $S^\ast$ was the cached witness score. The primary metric, fixed before the runs, is the certified error $E_{\rm cert}(3)=3S^\ast-\hat\Lambda(3)$. A pair counts as certified only if this is positive for every seed at $2^{21}$. The main-text threshold was 10 of 22 pairs. Since the floor is a valid lower bound, a TI output that is not too low can never be certified. There is therefore no false-alarm experiment.

\textbf{Standard TI: results.} Table~\ref{tab:r15m1} shows the budget dependence, and Table~\ref{tab:r15pairs} shows every pair. At $2^{21}$, 12 of 22 pairs are certified on both seeds and 16 on at least one, which is 28 of 44 runs. Over runs, the certified error has median 19.3 nats and maximum 115.4 nats (N.75, seed 101). Per pair, the minimum over seeds has median 5.1 nats and maximum 91.5 nats. Of the 16 pairs whose two-phase estimate is not returned by the released pipeline, 10 are certified on both seeds. Of the 6 returned pairs, 2 are certified (O.19 and N.139). At $\beta=2.0$, 2.5 and 3, the numbers of certified runs are 25, 28 and 28 of 44. The transposition-ball floor certifies 13 pairs on both seeds.

We say that a run nucleates at the first grid point at which its mean overlap with $w$ exceeds $0.3n$. Of the 28 certified runs, 22 were first certified before nucleation, while they were still stuck. The median offset of the first certified $\beta$ from the TI-based $\hat\beta_c$ is $+0.078$, and that of nucleation is $+0.117$. For context only, the median TI-based two-phase estimate of the standard-TI error at $\beta=3$ is 28.3 nats.

Seed dependence is large near the margin. Examples are N.141 ($+17.0$ and $-2.5$ nats), CD.21 ($+26.3$ and $-10.1$) and B.44 ($+14.8$ and $-1.3$). We added two further seeds on the six returned pairs after the primary count, which they do not change (Table~\ref{tab:r15x2}). They certify 15 of 24 runs, and 2 of 6 pairs on all four seeds. Every count must therefore state its seeds. After nucleation the true error stops growing, but the certified error keeps growing as the posterior concentrates on $w$. The value at $\beta=3$ therefore measures a persistent deficit, and $\beta=3$ is not a temperature of scientific interest.

\begin{table}[H]\centering\small
\caption{Witness floor against standard TI on 22 protein pairs, by TI budget. Certified: $E_{\rm cert}(3)>0$ on every seed. Not returned: pairs whose two-phase estimate does not pass the released screen. The nucleation offset uses the TI-based $\hat\beta_c$.}\label{tab:r15m1}
\resizebox{\linewidth}{!}{\begin{tabular}{lcccccc}
\toprule
TI budget & seeds & certified at $\beta{=}3$ & not returned & median $E_{\rm cert}(3)$ & max $E_{\rm cert}(3)$ & median $\beta_{\rm nuc}-\hat\beta_c$ \\
(per point / total) & & (all seeds) & (all seeds) & (nats, rigorous) & (nats, rigorous) & (TI-based $\hat\beta_c$) \\
\midrule
$2^{21}$ / $2^{29.6}$ & 2 & 12/22 & 10/16 & 19.3 & 115.4 & +0.12 \\
$2^{19}$ / $2^{27.6}$ & 1 & 17/22 & 12/16 & 42.0 & 151.9 & +0.15 \\
$2^{17}$ / $2^{25.6}$ & 2 & 19/22 & 14/16 & 72.5 & 279.5 & +0.22 \\
\bottomrule
\end{tabular}
}
\end{table}

\begin{table}[H]\centering\scriptsize
\caption{Certified error $E_{\rm cert}(3)$ in nats per pair and seed, where positive means certified. Columns: standard TI at $2^{21}$ per point with the point floor and with the coset floor, standard TI at $2^{17}$ per point, and PT-based TI (one seed). Released status is the screen of Table~\ref{tab:released}. A value of $-0.0$ is negative and rounds to zero.}\label{tab:r15pairs}
\begin{tabular}{lrlcccc}
\toprule
 & & released & \multicolumn{2}{c}{standard TI, $2^{21}$/point} & standard TI, $2^{17}$ & PT-based TI \\
pair & $n$ & status & point floor & coset floor & point floor & point floor \\
\midrule
N.74 & 50 & unres. & $-0.4$/$-0.6$ & $+0.2$/$-0.0$ & $-0.6$/$-1.9$ & $-0.8$ \\
CL.64 & 71 & pass & $-5.7$/$-4.5$ & $-1.2$/$-0.0$ & $-0.8$/$-3.0$ & $-3.5$ \\
O.19 & 103 & pass & $+6.6$/$+12.2$ & $+11.4$/$+17.1$ & $+36.0$/$+26.1$ & $+23.2$ \\
O.17 & 124 & pass & $-5.0$/$-6.0$ & $+4.4$/$+3.4$ & $+24.9$/$+2.9$ & $+5.0$ \\
N.141 & 142 & pass & $-2.5$/$+17.0$ & $+2.2$/$+21.7$ & $+47.3$/$+6.9$ & $+68.8$ \\
O.16 & 154 & multi & $-21.0$/$-24.2$ & $-6.7$/$-9.9$ & $-15.7$/$-12.8$ & $-21.6$ \\
N.185 & 160 & multi & $-4.6$/$+12.5$ & $+6.6$/$+23.8$ & $+72.1$/$+25.3$ & $+36.4$ \\
N.261 & 181 & unres. & $+79.9$/$+71.4$ & $+83.3$/$+74.7$ & $+141.3$/$+135.3$ & $+133.2$ \\
ID.55 & 183 & unres. & $+47.9$/$+45.1$ & $+57.3$/$+54.5$ & $+279.5$/$+276.3$ & $+74.2$ \\
B.44 & 185 & pass (retry) & $-1.3$/$+14.8$ & $+6.2$/$+22.3$ & $+72.9$/$+30.2$ & $+59.6$ \\
N.82 & 185 & unres. & $+56.6$/$+39.9$ & $+64.4$/$+47.8$ & $+88.8$/$+109.9$ & $+100.6$ \\
N.217 & 202 & unres. & $+52.5$/$+57.6$ & $+58.6$/$+63.6$ & $+95.7$/$+50.2$ & $+113.3$ \\
N.75 & 207 & unres. & $+115.4$/$+91.5$ & $+122.2$/$+98.3$ & $+139.7$/$+173.7$ & $+158.5$ \\
B.38 & 210 & unres. & $+79.5$/$+56.1$ & $+82.8$/$+59.5$ & $+166.0$/$+137.3$ & $+142.8$ \\
IL.74 & 213 & multi & $-16.0$/$-20.8$ & $-2.1$/$-7.0$ & $+20.3$/$+5.7$ & $-6.9$ \\
AdK cryst. & 214 & unres. & $+85.5$/$+43.9$ & $+89.0$/$+47.3$ & $+157.8$/$+155.7$ & $+131.3$ \\
AdK o/c & 214 & multi & $+3.7$/$+21.5$ & $+8.8$/$+26.6$ & $+68.1$/$+58.7$ & $+97.0$ \\
N.139 & 224 & pass & $+99.5$/$+72.9$ & $+102.5$/$+75.9$ & $+162.2$/$+114.9$ & $+142.2$ \\
CD.21 & 233 & unres. & $+26.3$/$-10.1$ & $+33.0$/$-3.4$ & $+74.1$/$+88.1$ & $+100.5$ \\
N.271 & 235 & unres. & $+60.8$/$+42.8$ & $+63.6$/$+45.7$ & $+198.2$/$+194.5$ & $+135.0$ \\
IL.55 & 238 & multi & $-1.3$/$-12.3$ & $+10.2$/$-0.8$ & $+56.6$/$+49.4$ & $+32.7$ \\
N.288 & 239 & unres. & $+66.8$/$+80.2$ & $+69.5$/$+82.9$ & $+142.1$/$+180.4$ & $+141.2$ \\
\bottomrule
\end{tabular}

\end{table}

\begin{table}[H]\centering\small
\caption{Standard TI at $2^{21}$ per point with four seeds on the six pairs returned by the released pipeline. Seeds 103 and 104 were added after the primary count.}\label{tab:r15x2}
\begin{tabular}{lcc}
\toprule
pair & seeds certified & $E_{\rm cert}(3)$, seeds 101/102/103/104 \\
\midrule
N.139 & 4/4 & $+99.5$ / $+72.9$ / $+79.4$ / $+95.6$ \\
O.19 & 4/4 & $+6.6$ / $+12.2$ / $+11.4$ / $+16.2$ \\
B.44 & 3/4 & $-1.3$ / $+14.8$ / $+14.8$ / $+38.4$ \\
N.141 & 3/4 & $-2.5$ / $+17.0$ / $+11.2$ / $+15.0$ \\
O.17 & 1/4 & $-5.0$ / $-6.0$ / $+1.1$ / $-0.4$ \\
CL.64 & 0/4 & $-5.7$ / $-4.5$ / $-4.8$ / $-4.4$ \\
\midrule
all & 15/24 runs & 2/6 pairs certified on all four seeds \\
\bottomrule
\end{tabular}

\end{table}

\textbf{Silent synthetic pairs.} On the 16 pairs of Section~\ref{sec:q2}, we ran standard TI up to $\beta_c^{\rm ref}+0.15$, with the four evaluation points inserted into the grid. We used $2^{17}$ and $2^{19}$ proposals per point and seeds 101--103. The graph-only witness was recomputed deterministically and checked against the stored score. We call an instance a witness success when the graph-only witness scores at least as high as the planted permutation. The floor certifies the TI estimate in all 14 witness-success instances, on every seed, at $+0.03$, $+0.08$ and $+0.15$. It certifies none at $-0.1$, and none in the two witness-failure instances (Table~\ref{tab:r15silent}). With the planted permutation as witness, the point floor certifies the two failure instances on all 6 runs at the three points above $\beta_c^{\rm ref}$. These failures are therefore failures to find a good configuration, not failures to capture enough mass. On the same instances, the per-chain $\lambda=0$ test, which is a different object, detects 0 of 246 wrong chains.

\begin{table}[H]\centering\small
\caption{Floor against standard TI on the 16 silent synthetic pairs. Runs certified, with 3 seeds per instance.}\label{tab:r15silent}
\begin{tabular}{lccccc}
\toprule
TI budget & instances & $\beta_c^{\rm ref}-0.1$ & $+0.03$ & $+0.08$ & $+0.15$ \\
\midrule
$2^{19}$ & witness success (14) & 0/42 & 42/42 & 42/42 & 42/42 \\
$2^{19}$ & witness failure (2) & 0/6 & 0/6 & 0/6 & 0/6 \\
$2^{17}$ & witness success (14) & 0/42 & 42/42 & 42/42 & 42/42 \\
$2^{17}$ & witness failure (2) & 0/6 & 0/6 & 0/6 & 0/6 \\
\bottomrule
\end{tabular}

\end{table}

\textbf{Structured-mass (coset) floor.} Take disjoint blocks $J_b$ of at most six positions. The distribution $q$ of Theorem~\ref{thm:witness} is a product over blocks of distributions on the bijections from $J_b$ onto $w(J_b)$. Positions outside the blocks keep $w$. Every tuple therefore defines a permutation, and $H(q)=\sum_bH(q_b)$. Within-block terms of $\E_qS$ are enumerated, with at most $6!=720$ bijections per block. Cross-block terms follow exactly from the block marginals by independence. The floor $\beta\E_qS+H(q)$ is deterministic given $q$, so it is a guaranteed bound up to floating point. It bounds the mass of a set of up to $(6!)^{n/6}$ permutations. Start with singleton positions. For every sampled permutation $\pi$, count the pair $(i,w^{-1}(\pi(i)))$ for each disagreement, then symmetrise the counts. In descending positive-count order, merge distinct blocks when their combined size is at most six. The observed co-exchanges come from samples in a $C$-restricted chain ($150\times2^{14}$ steps, seed 7), and $q$ is fitted by 8 sweeps of block-coordinate ascent. We ran three unit tests. In 12 of 12 enumerated cases at $n=9$, the floor is below $\log Z$. A single block covering $n=7$ positions gives $\log Z$ to within $2.5\times10^{-14}$. A Monte Carlo check of $\E_qS$ gives 55.928$\pm$0.027, against 55.920 from the formula. This floor is the standard Gibbs variational principle with a tractable family, not a new bound.

A decision rule fixed before any data determined whether the coset floor would appear in the main text. It required (a) a median gain over the point floor of at least 3 nats at $\hat\beta_c+0.1$. It also required either (b1) at least 2 more pairs certified at $\beta=3$ on both $2^{21}$ seeds, or (b2) a fall of at least 30\% in the median delay of still-stuck runs. The results were as follows.
\begin{itemize}\setlength{\itemsep}{0pt}
\item (a) The median gain was 7.3 nats, ranging from 2.7 on N.74 to 13.3 on N.185. For comparison, the transposition ball gains 2.9, and the gain at $\beta=3$ is 5.6.
\item (b1) The coset floor certifies 16 instead of 12 pairs, adding B.44, N.141, N.185 and O.17. O.17 moves from $-5.0$ and $-6.0$ nats to $+4.4$ and $+3.4$ nats.
\item (b2) The median delay fell by 29\%, just short of the 30\% threshold.
\end{itemize}
At $\hat\beta_c+0.1$ and $2^{21}$, the point floor certifies 22 of 44 runs and the coset floor 24 (Table~\ref{tab:r15mass}). On the silent pairs the coset floor changes nothing. Its gains are 0.01--0.5 nats, except for 1--2.8 nats on the two witness-failure pairs, which stay uncertified with the graph-only witness. The per-chain $\lambda=0$ result stays at 0 of 246, and the smallest shortfall moves only from 29.30 to 29.26 nats.

\begin{table}[H]\centering\small
\caption{Floors against standard TI. Pairs certified at $\beta=3$ on all seeds, and in parentheses the runs certified at the TI-based $\hat\beta_c+0.1$. Ball: transposition ball (exact sum). Best: the largest of the three floors.}\label{tab:r15mass}
\begin{tabular}{lccccc}
\toprule
TI budget & runs & \multicolumn{4}{c}{pairs certified at $\beta{=}3$, all seeds (runs certified at $\hat\beta_c{+}0.1$)} \\
 & & point & ball & coset ELBO & best \\
\midrule
$2^{21}$ & 44 & 12/22 (22/44) & 13/22 (22/44) & 16/22 (24/44) & 16/22 (24/44) \\
$2^{19}$ & 22 & 17/22 (12/22) & 19/22 (12/22) & 20/22 (15/22) & 20/22 (15/22) \\
$2^{17}$ & 44 & 19/22 (25/44) & 19/22 (25/44) & 20/22 (31/44) & 20/22 (31/44) \\
\midrule
\multicolumn{6}{l}{median gain over the point floor at $\hat\beta_c{+}0.1$: coset 7.3 nats, ball 2.9 nats (22 pairs)} \\
\bottomrule
\end{tabular}

\end{table}

\textbf{Delay law: predictive check.} We used the 110 standard-TI runs above (seeds 101 and 102, three budgets). For each run we predicted ``certified before nucleation'' if and only if its nucleation point exceeds $\hat\beta_c+\delta$. The inputs $\hat\beta_c$, $s_C(\hat\beta_c)$, $c_D$ and the score gap of Proposition~\ref{prop:anatomy}(d) come from the released two-phase curves. They are TI-based and averaged over the released replicates. We then observed whether the first certified $\beta$ on the 0.02 grid precedes nucleation. The prediction agreed in 104 of 110 runs, namely 41 of 44 at $2^{21}$, 20 of 22 at $2^{19}$ and 43 of 44 at $2^{17}$. There were 69 true positives, 35 true negatives, 6 false positives and no false negatives. Always predicting the majority class gives 69 of 110. All six misclassified runs were predicted to be certified before nucleation but nucleated first (\texttt{results/r15/summary\_delay.json}). This is a predictive check of an idealised statement with TI-based inputs, not a validation.

\textbf{PT-based TI.} We ran parallel tempering with 64 rungs uniform on $\beta\in[0,3]$, with rung 0 at $\beta=0$. Every replica started from a seeded uniform random permutation. Each sweep makes one random-transposition proposal per rung, followed by alternating even and odd neighbour swaps. Each run uses $2^{29}$ proposals ($2^{23}$ sweeps) and discards the first quarter. The estimate $\hat\Lambda_{\rm PT}$ is $\log n!$ plus the trapezoid rule over the rung means. We ran all 22 pairs with seed 1. PT reached exactly $S(w)$ on all 22 pairs and never exceeded it, so $S^\ast=S(w)$. The floor certifies PT-based TI at $\beta=3$ on 18 of 22 pairs, and on 16 at $\beta=2$. The certified error has median 85.6 nats and maximum 158.5 nats (N.75). The four uncertified pairs are N.74 ($-0.8$), CL.64 ($-3.5$), O.16 ($-21.6$) and IL.74 ($-6.9$) (Tables~\ref{tab:r15pt} and \ref{tab:r15pairs}). PT finds the witness score, but its high-$\beta$ rungs under-occupy the condensed phase, so the rung means are too low. The rung spacing of 0.048 also adds trapezoid error. The certificate bounds the error of the reported number, whatever its cause. This is one ladder, one budget and one seed, not a general statement about PT.

\begin{table}[H]\centering\small
\caption{Witness floor against PT-based TI (one seed).}\label{tab:r15pt}
\begin{tabular}{lcccc}
\toprule
TI method (total proposals) & certified at $\beta{=}3$ & median $E_{\rm cert}(3)$ & max $E_{\rm cert}(3)$ & certified at $\beta{=}2$ \\
\midrule
PT-TI, 64 rungs ($2^{29}$) & 18/22 & 85.6 & 158.5 & 16/22 \\
\bottomrule
\end{tabular}

\end{table}

\section{Held-out evaluation of the screen at matched compute}\label{app:r15p1}

\textbf{Pre-registration.} We fixed the protocol before any test instance was run, as is standard for confirmatory studies \citep{nosek2018preregistration} and has been done for held-out evaluations of graph algorithms \citep{mirsohi2026triangle}. The file \texttt{results/r15/p1\_heldout/PREREG.json} contains the protocol below, 15 operational definitions and the observations of development smoke tests. It also contains the SHA-256 hashes of all 19 relevant files, namely the evaluation scripts, the estimator and screen code, and the instance generator. The hashes still match the scripts that produced the summaries. Presentation and subset scripts are separate files. Smoke tests used development instances only.

\textbf{Development and test split.} We split by instance, not by seed. The development set contains every instance used before. These are the five reference instances, the 22 protein pairs, the 20 held-out validity pairs of Appendix~\ref{app:valid} and the 16 silent pairs. The test set contains 40 new synthetic pairs from the seed namespace $(2027,15,f,i)$, for family $f$ and index $i=0,\dots,9$, each with a random relabelling. They were processed in interleaved order, so that a partial run would be a balanced subset. There are four families.
\begin{itemize}\setlength{\itemsep}{0pt}
\item F1 is a single-component control with $n=60$, mean degree 7 and flip noise 0.03, as in the development generator.
\item F2 is a hidden middle with two components of 30 vertices, noise 0.03 and 0.12, and mean degree 7, as in the development generator.
\item F3 is a shifted control with $n=50$, mean degree 6 and noise 0.08.
\item F4 is a shifted hidden middle with components of 24 and 36 vertices, noise 0.03 and 0.10, and mean degree 7.
\item[] At $n=60$ and $k_0=18$ the middle-basin rule searches the open interval $(6,21)$. If the witness aligns both components, aligning only the low-noise component would give overlap near 30 in F2 or 24 in F4, beyond that interval. If the witness itself is partial, the overlap geometry changes. This gives a reason that the window check can be informative even when the middle-basin rule is silent.
\end{itemize}
All 40 instances, 80 pipeline runs and 80 comparator runs completed, with no failures.

\textbf{Target and reference.} The target is the matching accuracy $a(\beta)=\E_{\mu_\beta}[k(\pi,\pi^\star)]/n$ on $G=\{1.0,1.1,\dots,1.9\}$. Here $k(\pi,\pi^\star)$ counts the positions that agree with the planted permutation $\pi^\star$, which is used only for evaluation. The accuracy is linear in the marginals. The estimator therefore returns $\hat a=\hat\wC a_C+(1-\hat\wC)a_D$ by \eqref{eq:mix}, and the comparators compute it from their marginals. Evidence is not evaluated here, since the exact variable-selection results cover evidence accuracy. The reference uses overlap windows around $\pi^\star$, not around any method's witness, at each $\beta\in G$. It uses two seeds with $2^{20}$ steps per window. The value $a_{\rm ref}$ is their mean, and ${\rm SE}_{\rm ref}$ is half their difference. An instance is \emph{reference-uncertain} if $\max_\beta{\rm SE}_{\rm ref}>0.02$, and it stays in every denominator. The error of a run is $e=\max_{\beta\in G}|\hat a(\beta)-a_{\rm ref}(\beta)|$. The tolerances are $\varepsilon=0.05$ (primary) and 0.10.

\textbf{Arms.} The \emph{pipeline} arm is the frozen released pipeline. It searches for a graph-only witness with four restarts of $2^{21}$ steps. It uses $k_0=0.3n$, $\beta_{\rm hi}=6$, step 0.02, and $2^{18}$ steps per point with four times as many on $[1,2.5]$. It restarts after witness refinement, and the nested reference uses $2^{22}$ steps per level. The screen uses two seeds and at most one two-seed retry. Each instance gets two replicates, which re-seed the witness search, the TI and the nested reference. The \emph{comparator} arms are extended-range Wang--Landau in $S$ and witness-seeded PT (Appendix~\ref{app:details}), with one seed each. Each comparator is charged the larger of the two replicates' total proposals, including witness search, checks and retries. The charged comparator budget includes the search cost of replicate 1. PT starts its replicas at that replicate's final witness. Wang--Landau constructs its score range and runs without a witness; it uses the witness only to record overlap for evaluation. The pre-registration also fixed three operational definitions. F2 and F4 use mean degree 7. The Wang--Landau lower score limit is $\lfloor|E_A||E_B|/\binom n2\rfloor$, which needs no witness or two-phase run. A stricter window tolerance abstains where it would have needed a retry that was not run.

\textbf{Operating points and criteria.} We report four operating points.
\begin{itemize}\setlength{\itemsep}{0pt}
\item O0 returns every run with a crossing. All 80 runs had one.
\item O1 returns runs that pass on the first two-seed attempt.
\item O2, the primary point, is the released pipeline including the retry.
\item O2($t$) replaces the window tolerance 1 by $t\in\{0.25,0.5,2\}$, computed from stored values.
\end{itemize}
The 95\% intervals use an instance-cluster bootstrap with 2000 resamples. There were two pre-registered criteria. Criterion (S-a) requires, at O2 and $\varepsilon=0.05$, a false-pass rate of at most 0.10 and at most half that of O0, with O2 coverage of at least 0.5 on the controls. Criterion (S-b) requires the pipeline's 90\% error over runs returned at O2 to be at most that of the better comparator on the same instances.

\emph{Outcome.} S-a fails. The false-pass rate is 0.33, against both 0.10 and $0.5\times0.60=0.30$, although the control coverage of 1.00 meets its part. S-b holds. On the same 48 runs (27 instances), the pipeline's 90\% error is 0.124 and the better comparator's is 0.968. The reporting rule fixed for an S-a failure said that the screen ``did not reduce the error of returned estimates''. We did not use that sentence, because the screen did reduce the false-pass rate from 0.60 to 0.33, only not to the target.

\begin{table}[H]\centering\small
\caption{Held-out accuracy and coverage (empirical, 40 instances, 80 pipeline runs, comparators one run per instance). Brackets: 95\% instance-cluster bootstrap intervals. Last column: total proposals divided by the number of returned runs with $e\le0.05$.}\label{tab:r15p1}
\resizebox{\linewidth}{!}{\begin{tabular}{lcccccc}
\toprule
operating point & coverage & false-pass & false-pass & $e$ median & $e$ 90\% & $\log_2$ proposals \\
 & & $\varepsilon{=}0.05$ & $\varepsilon{=}0.10$ & (returned) & (returned) & per useful output \\
\midrule
O0 no screen & 1.00 [1.00, 1.00] & 48/80 [0.45, 0.75] & 36/80 & 0.082 & 0.403 & 30.5 \\
O1 first attempt & 0.59 [0.45, 0.71] & 15/47 [0.16, 0.49] & 6/47 & 0.026 & 0.121 & 30.5 \\
O2 released (primary) & 0.60 [0.46, 0.72] & 16/48 [0.17, 0.51] & 7/48 & 0.027 & 0.124 & 30.5 \\
O2, $t{=}0.25$ & 0.20 [0.11, 0.30] & 2/16 [0.00, 0.33] & 1/16 & 0.023 & 0.069 & 31.7 \\
O2, $t{=}0.5$ & 0.45 [0.31, 0.59] & 9/36 [0.09, 0.42] & 2/36 & 0.018 & 0.078 & 30.7 \\
O2, $t{=}2$ & 0.72 [0.59, 0.85] & 26/58 [0.27, 0.62] & 16/58 & 0.042 & 0.189 & 30.5 \\
\midrule
Wang--Landau (matched) & 1 & 36/40 & 35/40 & 0.843 & 0.965 & 32.6 \\
witness PT (matched) & 1 & 39/40 & 32/40 & 0.409 & 0.965 & 34.6 \\
\bottomrule
\end{tabular}
}
\end{table}

\begin{figure}[H]
\centering
\includegraphics[width=\textwidth]{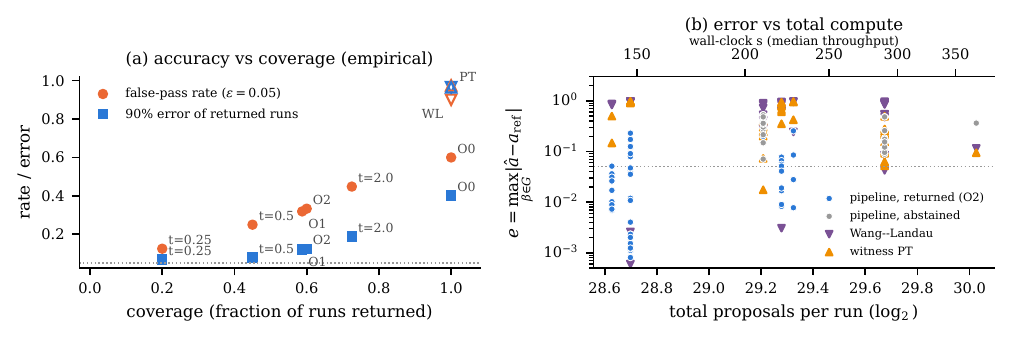}
\vspace{-3mm}
\caption{Held-out evaluation (empirical). (a) False-pass rate at $\varepsilon=0.05$ and 90\% error of returned runs against coverage, for the operating points of the screen and for the comparators (coverage 1). (b) Error of each run against its total compute in proposals, with wall-clock seconds at the median throughput on the top axis. The dotted line is $\varepsilon=0.05$.}
\label{fig:r15p1}
\end{figure}

\textbf{Results by family and subset.} Table~\ref{tab:r15p1} and Figure~\ref{fig:r15p1} give accuracy and coverage at every operating point. Table~\ref{tab:r15inst} lists every instance and run. Table~\ref{tab:r15fam} splits the results by family, and Table~\ref{tab:r15sub} by reference certainty and family type. On the controls, the screen returned all 40 runs with 8 false passes, none with $e$ above 0.10. On F3 these errors were $e=0.051$--$0.077$. On the hidden-middle families, it returned 8 of 40 runs, all of them false passes, and 7 of the 8 had errors above 0.10. Without the screen, all 40 of these runs had $e>0.05$. Every one of the 32 abstentions at O2 had $e>0.05$, the smallest being 0.071. All 32 runs with $e\le0.05$ were returned. The cost per useful output ($e\le0.05$) was $2^{30.5}$ proposals (492\,s) for the pipeline. It was $2^{32.6}$ for Wang--Landau, with 4 useful outputs, and $2^{34.6}$ for PT, with 1 useful output. Of the 40 instances, 22 are reference-uncertain (F4: 10, F2: 7, F3: 4, F1: 1). A post-hoc check, which was not pre-registered, looked at F4\_i0 at $\beta=1.3$. There the two reference seeds still disagree with windows four times longer (0.92 against 0.35). So the references themselves do not mix at the transition on hidden-middle instances.

\begin{table}[H]\centering\small
\caption{Held-out results by family at O2 and $\varepsilon=0.05$. False passes per returned run, and comparator false passes per instance.}\label{tab:r15fam}
\begin{tabular}{lcccccc}
\toprule
family & runs & O0 fp & O2 cov & O2 fp & WL fp & PT fp \\
\midrule
F1 & 20 & 2/20 & 1.00 & 2/20 & 8/10 & 10/10 \\
F2 & 20 & 20/20 & 0.35 & 7/7 & 9/10 & 10/10 \\
F3 & 20 & 6/20 & 1.00 & 6/20 & 9/10 & 10/10 \\
F4 & 20 & 20/20 & 0.05 & 1/1 & 10/10 & 9/10 \\
\bottomrule
\end{tabular}

\end{table}

\begin{table}[H]\centering\small
\caption{Held-out results by subset. Reference-certain means $\max_\beta{\rm SE}_{\rm ref}\le0.02$. The subset analysis was added after the results and is not pre-registered.}\label{tab:r15sub}
\begin{tabular}{lcccccc}
\toprule
subset & instances & runs & O0 false passes & O2 returned & O2 false passes & O2 $e$, 90\% \\
\midrule
reference-certain & 18 & 36 & 11/36 & 33/36 & 8/33 & 0.08 \\
reference-uncertain & 22 & 44 & 37/44 & 15/44 & 8/15 & 0.15 \\
controls (F1, F3) & 20 & 40 & 8/40 & 40/40 & 8/40 & 0.07 \\
hidden middle (F2, F4) & 20 & 40 & 40/40 & 8/40 & 8/8 & 0.24 \\
\bottomrule
\end{tabular}

\end{table}

\textbf{Comparators.} A post-hoc check on F1\_i2 shows why the comparators fail. At $\beta=1.0$--$1.1$ both phases are metastable, with no melting and no nucleation in $2^{25}$ MH steps. PT at $2^{27}$ depends on its initialisation. From a random start it stays diffuse up to $\beta=1.8$, and from the witness it stays condensed down to $\beta=1.0$. The comparators' errors are therefore hysteresis across the first-order transition, not a reference artefact, and they are largest near $\beta_c$. We also tried a second seed with a rule fixed before those runs. The rule abstains if the two seeds' $a(\beta)$ differ by more than 0.05 at any $\beta\in G$, and otherwise returns the average, charged at twice the budget. Wang--Landau then returned 20 of 40 instances and PT 11, with 19 and 11 false passes (Table~\ref{tab:r15x1}). The two seeds agree on the same wrong answer. These comparisons use one Wang--Landau schedule, one PT ladder and one budget, at which the comparators are not equilibrated. They do not show that these methods cannot work.

\begin{table}[H]\centering\small
\caption{Comparators with one seed and with a two-seed agreement abstention ($B$ is the pipeline's matched budget).}\label{tab:r15x1}
\begin{tabular}{llcccc}
\toprule
comparator & rule & budget & returned & false passes & $e$, 90\% \\
\midrule
Wang--Landau & one seed & $B$ & 40/40 & 36/40 & 0.97 \\
 & two seeds agree & $2B$ & 20/40 & 19/20 & 0.95 \\
witness PT & one seed & $B$ & 40/40 & 39/40 & 0.97 \\
 & two seeds agree & $2B$ & 11/40 & 11/11 & 0.97 \\
\bottomrule
\end{tabular}

\end{table}

\textbf{Compute.} Summed over the 80 runs, the pipeline's proposals by component are as follows. Witness search used $7.5\times10^8$ and the estimator $1.89\times10^{10}$. Restarts after witness refinement (28 runs) used $6.9\times10^9$, the nested reference $4.2\times10^8$, the checks $1.43\times10^{10}$ and the retries (33 runs) $6.1\times10^9$. Table~\ref{tab:ledger} lists the compute of all experiments in this and the previous appendix.

\begin{table}[H]\centering\small
\caption{Compute ledger for Appendices~\ref{app:r15cert} and \ref{app:r15p1}, summed over the per-job result files. CPU-hours are summed wall-clock seconds of single processes on the 2-core machine.}\label{tab:ledger}
\begin{tabular}{lrrr}
\toprule
item & jobs & proposals & CPU-h \\
\midrule
standard TI, 22 proteins + 16 synthetic (TI only) & 206 & $2^{35.41}$ & 12.25 \\
\quad synthetic witness re-search (within these runs) & & $2^{29.75}$ & (incl.) \\
held-out references (40 instances) & 40 & $2^{34.49}$ & 1.91 \\
held-out pipeline (80 runs, all components) & 80 & $2^{35.46}$ & 4.38 \\
held-out Wang--Landau (40, charged) & 40 & $2^{34.62}$ & 2.84 \\
held-out witness PT (40, charged) & 40 & $2^{34.62}$ & 3.13 \\
coset-floor blocks (22 + 16 pairs) & 38 & $2^{30.54}$ & 0.50 \\
PT-based TI (22 pairs) & 22 & $2^{33.46}$ & 4.19 \\
comparators, second seed (80) & 80 & $2^{35.62}$ & 5.84 \\
standard TI, extra seeds (12) & 12 & $2^{33.15}$ & 2.16 \\
\midrule
total (excl. smoke tests, post-hoc checks) & & $2^{37.84}$ & 37.2 \\
\bottomrule
\end{tabular}

\end{table}

\begin{table}[H]\centering\scriptsize
\caption{Every held-out instance (no instance or run omitted). ${\rm SE}_{\rm ref}$: largest reference half-spread over $G$ ($^\ast$reference-uncertain). Status: released pipeline for replicates 1 and 2. Errors $e$ are given for both replicates and the two comparators.}\label{tab:r15inst}
\begin{tabular}{lcccccc}
\toprule
instance & SE$_{\rm ref}$ & status (rep 1 / 2) & $e$ rep 1 & $e$ rep 2 & $e$ WL & $e$ PT \\
\midrule
F1-i0 & 0.002 & pass / pass & 0.002 & 0.004 & 0.969 & 0.968 \\
F2-i0* & 0.073 & pass / unresolved & 0.173 & 0.185 & 0.085 & 0.154 \\
F3-i0 & 0.005 & pass / pass & 0.008 & 0.010 & 0.003 & 0.776 \\
F4-i0* & 0.324 & unresolved / unresolved & 0.532 & 0.528 & 0.283 & 0.243 \\
F1-i1 & 0.007 & pass / pass & 0.008 & 0.002 & 0.970 & 0.970 \\
F2-i1* & 0.131 & unresolved / unresolved & 0.488 & 0.485 & 0.903 & 0.253 \\
F3-i1 & 0.013 & pass / pass & 0.077 & 0.077 & 0.630 & 0.611 \\
F4-i1* & 0.239 & unresolved / unresolved & 0.361 & 0.355 & 0.295 & 0.301 \\
F1-i2 & 0.001 & pass / pass & 0.001 & 0.001 & 0.001 & 0.965 \\
F2-i2* & 0.032 & pass / unresolved & 0.120 & 0.089 & 0.545 & 0.063 \\
F3-i2 & 0.019 & pass / pass & 0.066 & 0.056 & 0.642 & 0.914 \\
F4-i2* & 0.077 & unresolved / unresolved & 0.461 & 0.107 & 0.849 & 0.092 \\
F1-i3* & 0.048 & pass / pass & 0.079 & 0.091 & 0.965 & 0.954 \\
F2-i3* & 0.068 & unresolved / pass & 0.259 & 0.256 & 0.957 & 0.215 \\
F3-i3* & 0.078 & pass / pass & 0.007 & 0.009 & 0.897 & 0.666 \\
F4-i3* & 0.088 & unresolved / unresolved & 0.362 & 0.333 & 0.894 & 0.201 \\
F1-i4 & 0.007 & pass / pass & 0.043 & 0.047 & 0.948 & 0.947 \\
F2-i4* & 0.064 & pass / unresolved & 0.085 & 0.396 & 0.243 & 0.423 \\
F3-i4 & 0.003 & pass / pass & 0.017 & 0.017 & 0.923 & 0.903 \\
F4-i4* & 0.110 & unresolved / unresolved & 0.071 & 0.363 & 0.530 & 0.245 \\
F1-i5 & 0.013 & pass / pass & 0.012 & 0.011 & 0.968 & 0.969 \\
F2-i5* & 0.101 & unresolved / unresolved & 0.275 & 0.258 & 0.912 & 0.100 \\
F3-i5 & 0.004 & pass / pass & 0.009 & 0.007 & 0.829 & 0.148 \\
F4-i5* & 0.024 & unresolved / unresolved & 0.305 & 0.346 & 0.414 & 0.018 \\
F1-i6 & 0.001 & pass / pass & 0.002 & 0.002 & 0.003 & 0.945 \\
F2-i6* & 0.211 & unresolved / unresolved & 0.176 & 0.175 & 0.880 & 0.278 \\
F3-i6 & 0.008 & pass / pass & 0.051 & 0.048 & 0.949 & 0.938 \\
F4-i6* & 0.060 & unresolved / unresolved & 0.215 & 0.149 & 0.836 & 0.073 \\
F1-i7 & 0.009 & pass / pass & 0.001 & 0.002 & 0.935 & 0.906 \\
F2-i7 & 0.010 & unresolved / unresolved & 0.364 & 0.361 & 0.115 & 0.095 \\
F3-i7* & 0.046 & pass / pass & 0.036 & 0.031 & 0.863 & 0.500 \\
F4-i7* & 0.022 & unresolved / unresolved & 0.096 & 0.530 & 0.539 & 0.495 \\
F1-i8 & 0.010 & pass / pass & 0.035 & 0.028 & 0.952 & 0.944 \\
F2-i8 & 0.008 & pass (retry) / pass & 0.199 & 0.124 & 0.722 & 0.395 \\
F3-i8* & 0.023 & pass / pass & 0.026 & 0.019 & 0.923 & 0.801 \\
F4-i8* & 0.062 & pass / unresolved & 0.125 & 0.122 & 0.477 & 0.052 \\
F1-i9 & 0.001 & pass / pass & 0.001 & 0.001 & 0.967 & 0.967 \\
F2-i9 & 0.018 & pass / unresolved & 0.230 & 0.155 & 0.042 & 0.229 \\
F3-i9* & 0.059 & pass / pass & 0.052 & 0.041 & 0.838 & 0.352 \\
F4-i9* & 0.073 & unresolved / unresolved & 0.482 & 0.482 & 0.894 & 0.061 \\
\bottomrule
\end{tabular}

\end{table}

\section{A single-bit example with an exact reference}\label{app:toy}
Under the uniform prior, the total weight of strings with $k$ ones at power $\lambda$ is
\[
u_k(\lambda)=2^{-40}\binom{40}{k}\exp\{56\lambda\,2^{k-40}\}.
\]
Summing $u_k$ gives the normaliser. The region $C=\{k\ge37\}$ has prior mass $10{,}701/2^{40}$ and carries half the mass at $\lambda_c=0.49510946$. At $\lambda=1$ nearly all the posterior mass lies on the all-ones witness. This concentration explains why a single term gives such a tight floor here. A witness two bits away gives a log floor of $14-40\log 2$, too low to expose the trapped estimate.

For seeds 0--4, standard TI starts from the prior and warm-starts a single-bit Metropolis chain along the 41-point grid $\lambda_i=(i/40)^4$. At each point we discard the first quarter of $2^{16}$ proposals. The likelihood depends on the string only through $k$, and single-bit moves change $k$ by at most one. So $k$ is itself a birth--death chain on $\{0,\dots,40\}$; at $\lambda=0$ it is the Ehrenfest urn \citep{levin2017markov}. The same structure governs mutant counts in Moran models \citep{gorgi2026moran,moran1958random}. Propagating its exact law along the schedule gives a 0.059 probability of entering $C$ at least once. Across the five measured runs, no retained draw entered $C$. At the endpoint, classical split-$\widehat R$ for the overlap was 0.9998, computed across the five traces after retaining every 64th post-burn-in draw. At the endpoint their log-evidence estimates ranged from 0.00055 to 0.00063 nats. The first grid point at which the witness certified a deficit was $\lambda=0.522$ in every run. At $\lambda=1$ the certified deficit was about 28.27 nats.

\begin{figure}[H]\centering
\includegraphics[width=0.95\textwidth]{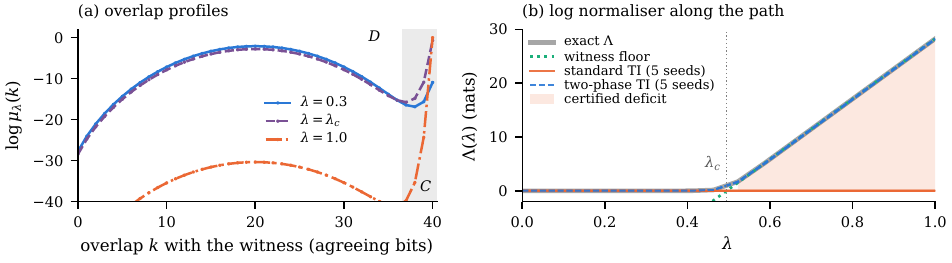}
\caption{Left: exact log probabilities of the overlap count. The shaded band marks strings with at least 37 ones. Right: exact log normaliser, witness floor and five runs each of standard and two-phase TI. The shaded gap is the amount certified for the first standard-TI run at the plotted grid points. The five standard curves nearly coincide.}\label{fig:toy}
\end{figure}

Two-phase TI starts the diffuse chain from the prior conditional on $D$ and the condensed chain at the witness. It uses exact prior anchors and the same budget per region, twice the total proposals of standard TI. Its five endpoint errors ranged from $-0.1521$ to $+0.0256$ nats. Both integrals use the same grid; substituting exact conditional means yields an endpoint quadrature error of $-0.026$ nats. The example was chosen to show trapping at this budget after exact escape calculations indicated that a 30-bit version would usually reach $C$. Scripts: \texttt{revision/scripts/e1\_toy.py} and \texttt{e1\_figure.py}.

\section{Witness quality at fixed TI estimates}\label{app:sensitivity}
For each target we held the saved TI output fixed and changed only the configuration used in the floor. Table~\ref{tab:witnessquality} counts positive deficits. In variable selection the comparison includes 24 strong-signal targets. Only 23 had a saved full-model backward candidate. In the one strong-signal case where even the selected witness gave no certificate, standard TI exceeded the exact log evidence by 0.64 nats. None of the candidates certified underestimation on the three weak-signal controls.

\begin{table}[H]\centering
\caption{Sensitivity of detection to the witness. Variable-selection rows use saved candidates. Protein rows compare the cached graph-only witness with random perturbations of it, against the same two saved high-budget TI runs per pair. The last row gives counts out of 22 after one, two and five transpositions, respectively.}\label{tab:witnessquality}
\begin{tabular}{lc}
\toprule
Witness & Standard TI certified too low \\
\midrule
\multicolumn{2}{l}{\emph{Variable selection, 24 strong-signal instances, $\lambda=1$}}\\
Greedy forward search & 0/24 \\
Lasso support + backward elimination & 17/24 \\
Backward elimination from the full model & 22/23 \\
Best state visited by 12 MH chains & 9/24 \\
Selected witness (best log posterior) & 23/24 \\
\midrule
\multicolumn{2}{l}{\emph{Proteins, 22 pairs, $\beta=3$, both seeds at $2^{21}$}}\\
Cached graph-only witness & 12/22 \\
Witness with 1 / 2 / 5 random transpositions & 10 / 4 / 0 \\
\bottomrule
\end{tabular}

\end{table}

The protein perturbations illustrate the effect of score loss on the floor. They do not measure how often an optimiser returns such a witness or how a correction based on it would perform. In a separate search check on four reference pairs with two seeds each, one default-budget restart matched the cached score in seven of eight searches. On O.19 one restart scored 204 against the cached 282. Across three smaller budgets the search reached the cached score in three of 24 attempts. These counts concern individual restarts; the released procedure takes the best of four. Script: \texttt{revision/scripts/e2\_witness\_quality.py}.

\end{document}